\documentclass[11pt,a4paper]{article}

\usepackage[T1]{fontenc}
\usepackage[english]{babel}
\usepackage{lmodern}
\usepackage{microtype}
\usepackage{setspace}
\usepackage[margin=25mm]{geometry}

\usepackage{amsmath,amssymb,amsthm}

\usepackage[authoryear,round]{natbib}
\setcitestyle{aysep={,},citesep={;}}
\usepackage{xcolor}

\usepackage{booktabs,graphicx}
\usepackage{xurl,placeins}
\usepackage{tikz,pgfplots}
\usepackage{caption}

\pgfplotsset{compat=1.18}

\newtheoremstyle{paperresult}
    {8pt plus 2pt minus 1pt}
    {8pt plus 2pt minus 1pt}
    {\itshape}
    {}
    {\bfseries}
    {.}
    {0.5em}
    {\thmname{#1}\thmnumber{ #2}%
     \thmnote{ {\normalfont(#3)}}}

\theoremstyle{paperresult}

\newtheorem{theorem}{Theorem}[section]
\newtheorem{proposition}[theorem]{Proposition}

\newtheorem{corollary}[theorem]{Corollary}
\newtheorem{example}[theorem]{Example}

\newtheoremstyle{paperdefinition}
    {8pt plus 2pt minus 1pt}
    {8pt plus 2pt minus 1pt}
    {\normalfont}
    {}
    {\bfseries}
    {.}
    {0.5em}
    {\thmname{#1}\thmnumber{ #2}%
     \thmnote{ {\normalfont(#3)}}}

\theoremstyle{paperdefinition}

\newtheorem{remark}[theorem]{Remark}

\newcommand{\Sh}{\operatorname{Sh}}
\newcommand{\Ba}{\operatorname{B}}
\newcommand{\Bet}{\operatorname{Bet}}

\usepackage{hyperref}

\hypersetup{
    hidelinks,
    pdftitle={What Makes a Link Critical?
Shapley and Banzhaf Values for Edge Centrality}
}

\title{What Makes a Link Critical? Shapley and Banzhaf Values for Edge Centrality}
\author{Encarnaci\'on Algaba\thanks{Corresponding author. Department of Applied Mathematics II and IMUS, University of Seville, Camino de los Descubrimientos s/n, 41092 Seville, Spain. E-mail: \texttt{ealgaba@us.es}.}
\and Juan Carlos Gon\c{c}alves-Dosantos\thanks{i-MInD, Universidad Miguel Hernández, Avda. de la Universidad s/n, 03202 Elche, Spain. E-mail: \texttt{jgoncalves@umh.es}.}}
\date{}

\begin{document}
\maketitle
\begin{abstract}
A rail segment can rank first under two measures of
importance even though its closure leaves all stations
connected. We study a cooperative game in which links are players and each coalition is worth the total demand it connects. Single-link calibration and balanced deletion--contraction characterize the probabilistic Banzhaf edge value, while component efficiency and balanced link deletion characterize the Shapley edge value.
Deletion and contraction preserve the demand model and yield path and cycle
criteria for complementarity and substitution. For fixed nonnegative demand, the game
is convex if and only if every connected pair with positive demand
has a unique simple path. This gives a linear-time convexity test
when positive demands are listed explicitly and a polynomial-time
algorithm for computing both values in the convex case. On trees,
each link receives at least as much under Shapley as under Banzhaf.
The rankings agree for every nonnegative demand vector precisely
when the tree is a star or a three-link path. In networks with cycles,
even a bridge can receive a larger payoff under Banzhaf than under Shapley. We apply the two rules
to Seville Metro Line~1 and a subnetwork of central Madrid. With the Madrid demand matrix updated in 2023, both values yield the same top-three ranking
but reverse the order of 36 of the 171 pairs. Closing the top-ranked
segment alone leaves all stations connected. If the alternative
access to Plaza de Espa\~na is already closed, the same closure
disconnects the endpoints of 4,469 trips.

\end{abstract}


\section{Introduction}

The shortest route from Sol to Plaza de Espa\~na in
the Madrid Metro passes through Callao. In the Madrid matrix, this pair accounts for 1,901 of the
19,676 trips in the subnetwork studied in this paper.
Although these trips represent only 9.7\% of the total,
they have a substantial effect on the ranking of the
Callao--Plaza de Espa\~na segment. Both the Shapley
and Banzhaf values rank this segment first. Setting
demand between Sol and Plaza de Espa\~na to zero,
while keeping all other demands unchanged, moves
the segment to seventh place under the Shapley value
and fifth under the Banzhaf value.

Which routes should count when assessing a segment?
For each pair of stations, edge betweenness credits
a segment with the fraction of shortest paths that
use it \citep{freeman1977,brandes2001}. During a
disruption, however, a longer route may be the only
one available. We therefore ask how much additional
demand would be served by reopening a segment,
given the other segments in service. The Shapley
and Banzhaf values average this marginal contribution
over the same network configurations but assign
different weights to them. We investigate when
these differences affect the magnitude of the
allocations and the resulting link rankings.

\citet{myerson77} introduced graph-restricted games to study how
communication constraints affect cooperation among players.
The position value assigns each node half the Shapley payoff
of every link incident to it. \citet{Meessen1988} introduced this
value, and \citet{borm} characterized it on cycle-free networks.
\citet{algaba2000position} extended the construction to union-stable
systems by using the basis of feasible coalitions in place of the
links of a graph. \citet{algaba2004position} compared the resulting
position value with its counterpart for hypergraphs. For graphs,
see also the axiomatization of the position value for node payoffs by \citet{slikker2005a} and the
decomposition of network communication games by \citet{dietzenbacher2017}.

\citet{algabaESWA} use the position value to assess links and nodes
in real networks. \citet{MansoorChen2026} identify critical road links
by their Shapley contributions to network safety. We compare the payoffs of
individual links before each payoff is split between its endpoints.

The Shapley edge value is the payoff of a link in the restricted link game of \citet{borm}, from which the position value is obtained. \citet{slikker2005a} characterizes the position value for node payoffs by component efficiency and balanced link contributions. We work at the level of links. For the Shapley value, our characterization is the link-level counterpart of the balanced contributions of \citet{myerson} applied to this game. Our main contributions are a deletion--contraction characterization of the probabilistic Banzhaf edge value, a convexity criterion with a linear-time test, a characterization of the trees on which both values induce identical rankings for every nonnegative demand vector, and the application to rankings under observed demand.

The choice of players depends on the transport problem at hand.
\citet{hadas2017} use transferable utility (TU) games to assess
how individual nodes contribute to meeting travel demand.
\citet{algaba2019horizontal} study how transport companies that
offer a common travel card can share the resulting profit.
They use a colored graph to identify which company operates each
service. In our application, the players are the rail segments
between consecutive stations.

The definition of a successful connection also matters.
In the spanning connectivity games of \citet{aziz2009}, a coalition
of links wins if it connects all nodes. \citet{dallaglio2019} study
orders of criticality in graph connection games. A transport network
can still serve many passengers when some stations are isolated.
We therefore assign a nonnegative demand to each unordered pair of
nodes and credit a coalition with the demand of every pair it connects.
Each pair counts once, regardless of how many routes are available.

We compare two rules on this same game. The Shapley value
\citep{shapley} averages marginal contributions over all orderings
of the links. The probabilistic Banzhaf value \citep{banzhaf,dubey1979}
gives equal weight to all coalitions of the other links.
Our question concerns ordinal equivalence. \citet{freixas2012}
establish that three power indices induce the same ranking on
semicomplete simple games. Here we fix the network and ask whether
the two rules rank its links in the same order for \emph{every}
nonnegative demand vector.

Different payoffs can yield identical rankings. Consider four stations
in a line, with unit demand between the end stations only. A link
completes the route if both other links are already available.
In a random ordering it is last with probability $1/3$. In a
uniformly chosen subset of the other links, both are present with
probability $1/4$. These are the Shapley and Banzhaf payoffs of
each link.

Now extend the line by one station and assign demand $7/24$
between the new station and its neighbor. The new link alone
serves this demand and receives $7/24$ under both rules. The
original payoffs are unchanged. Since $1/4<7/24<1/3$, the new
link ranks last under Shapley and first under Banzhaf.

The example raises two questions. Which trees
guarantee that both values induce the same ranking for every nonnegative demand
vector? How sensitive is the ranking to the demand
for a single journey?

We introduce deletion and contraction of communication
situations. These operations preserve the demand model
and provide a common framework for the axiomatic
characterizations of both edge values and the graphical
analysis of complementarity and substitution.

Our results establish that network structure and
demand play different roles in determining the
properties of the edge game. For a fixed network,
convexity depends only on which pairs of nodes have
positive demand and can be tested in linear time.
The relative magnitudes and rankings of individual
link allocations may also depend on how demand is
distributed across these pairs. On trees, the Shapley value weakly dominates the Banzhaf value. Universal ranking agreement within this class holds precisely for stars and three-link paths.

We then examine how alternative routes affect the
allocations of links on cycles and bridges. The
applications to Seville and Madrid illustrate the
role of demand. In Madrid, we also investigate how
the choice between two maintenance jobs changes when
another segment is already closed.

\section{Cooperative games and edge values}
\label{sec:prelim}
\label{sec:values}

A cooperative game with transferable utility (TU game) is a pair
$(N,v)$, where $N$ is a finite set of players and
$v:2^N\to\mathbb R$ is a characteristic function satisfying
$v(\emptyset)=0$. For each coalition $S\subseteq N$, $v(S)$
is the worth its members can jointly obtain. We denote by
$\mathcal G(N)$ the vector space of TU games on $N$ and by
$v|_S$ the restriction of $v$ to $2^S$.

For each nonempty coalition $T\subseteq N$, the unanimity
game $u_T$ assigns worth one to a coalition $S$ if $T\subseteq S$
and zero otherwise. Since the unanimity games form a basis of
$\mathcal G(N)$, every game $v\in\mathcal G(N)$ admits a unique
representation
\[
 v=\sum_{\emptyset\ne T\subseteq N}\Delta_v(T)u_T,
 \qquad
 \Delta_v(T)=\sum_{S\subseteq T}(-1)^{|T|-|S|}v(S),
\]
where $\Delta_v(T)$ is the Harsanyi dividend of coalition $T$ \citep{Harsanyi1959}.

A communication situation $G=(N,v,E)$ consists of a TU game
$(N,v)$ and an undirected graph $(N,E)$, where the nodes
represent the players and $E$ is a finite set of labeled
communication links \citep{myerson77,borm}. We allow parallel
links and loops, as both may arise under contraction.
A link is a \emph{bridge} if its deletion increases the
number of connected components.

For $S\subseteq N$ and $L\subseteq E$, let $L(S)$ denote
the set of links in $L$ with both endpoints in $S$, and
let $S/L$ be the partition of $S$ into the connected
components of $(S,L(S))$, including isolated nodes. The graph-restricted game $(N,v^L)$ is defined by
$v^L(S)=\sum_{C\in S/L}v(C)$ for every $S\subseteq N$.
Thus, players can cooperate only within their respective
connected components.

To assess the contribution of the links themselves, we
consider the \emph{edge game} $(E,r_G)$, referred to as
the restricted link game by \citet{borm} and
\citet{slikker2005a}. The worth of a coalition of links
is the gain in cooperation relative to isolation,
\begin{equation}\label{eq:edgegame}
 r_G(L)=v^L(N)-v^\emptyset(N)
       =v^L(N)-\sum_{i\in N}v(\{i\}),
 \qquad L\subseteq E.
\end{equation}
This normalization ensures that $r_G(\emptyset)=0$
without affecting marginal contributions. If $v$ is
zero-normalized, i.e., $v(\{i\})=0$ for every $i\in N$,
then $r_G(L)=v^L(N)$.

A \emph{link allocation rule}
$\psi$ assigns to each communication situation $G$ with
$E\ne\emptyset$ a vector $\psi(G)\in\mathbb R^E$, where
$\psi_e(G)$ denotes the payoff assigned to link $e$.

We now consider a particular class of communication
situations, referred to as the \emph{weighted
connectivity model}. Each unordered pair of distinct
nodes $\{i,j\}$ is assigned a nonnegative connectivity
demand $d_{ij}=d_{ji}$, and the underlying TU game
is defined by
\[
 v(S)=\sum_{\substack{i,j\in S\\i<j}}d_{ij},
 \qquad S\subseteq N.
\]
The condition $i<j$ counts each pair once. A singleton contains no pair, so
$v(\{i\})=0$ for every $i$. Under unit demand the worth of $S$
is simply the number of unordered pairs in $S$, namely
$v(S)=\binom{|S|}{2}$. Since this game is zero-normalized, the general
definition of the edge game in \eqref{eq:edgegame}
reduces to
\[
 r_G(L)=v^L(N)
 =\sum_{C\in N/L}v(C)
 =\sum_{C\in N/L}\sum_{\substack{i,j\in C\\ i<j}}d_{ij},
 \qquad L\subseteq E.
\]
A pair contributes its demand once, however many routes connect
its endpoints. Under unit demand, $r_G(L)$ simply counts connected
pairs.

If the endpoints of a new link are already connected, its
marginal contribution is zero. Otherwise it joins two components
$A$ and $B$ and adds $\sum_{i\in A,j\in B}d_{ij}$ to worth.
All marginal contributions are therefore nonnegative.

\subsection{Shapley and Banzhaf edge values}

The Shapley value \citep{shapley} and the probabilistic Banzhaf
value \citep{banzhaf,dubey1979} differ in the probabilities they assign
to the coalitions a player joins.

Let $(N,v)$ be a TU game with $n=|N|\geq 1$.
For each player $i\in N$, the Shapley and probabilistic
Banzhaf values are given, respectively, by
\begin{align}
 \Sh_i(N,v)
 &=\sum_{S\subseteq N\setminus\{i\}}
 \frac{|S|!(n-|S|-1)!}{n!}
 \bigl[v(S\cup\{i\})-v(S)\bigr],\\
 \Ba_i(N,v)
 &=\frac{1}{2^{n-1}}\sum_{S\subseteq N\setminus\{i\}}
 \bigl[v(S\cup\{i\})-v(S)\bigr].
\end{align}
Both values admit a probabilistic interpretation as expected
marginal contributions. For the Shapley value, $S$ is the set
of players preceding $i$ in a uniformly random ordering of $N$.
For the probabilistic Banzhaf value, $S$ is drawn uniformly
from all subsets of $N\setminus\{i\}$ or, equivalently,
each player other than $i$ is included in $S$ independently
with probability $1/2$.

Unlike the Shapley value, the probabilistic Banzhaf value
need not be efficient. Throughout the paper, we use the term
\emph{Banzhaf value} for this probabilistic version without
further normalization. For discussions of the fairness properties
of the Shapley value and the classical properties of the Banzhaf
value, see \citet{algabaHandbook} and
\citet{dubey1979}, respectively. By linearity, it suffices to evaluate both rules on unanimity games.

\begin{proposition}\label{prop:unanimity}
For every nonempty $T\subseteq N$ and every $i\in N$,
\[
 \Sh_i(N,u_T)=
 \begin{cases}
  \dfrac{1}{|T|}, & \text{if } i\in T,\\
  0, & \text{otherwise},
 \end{cases}
 \qquad
 \Ba_i(N,u_T)=
 \begin{cases}
  2^{1-|T|}, & \text{if } i\in T,\\
  0, & \text{otherwise}.
 \end{cases}
\]
\end{proposition}

\begin{proof}
A player outside $T$ always contributes zero. For $i\in T$,
the marginal contribution is one if the coalition contains
all members of $T\setminus\{i\}$ and zero otherwise.
In a uniformly random ordering, this happens precisely when
$i$ is the last member of $T$ to arrive, with probability
$1/|T|$. Under independent inclusion with probability $1/2$,
all $|T|-1$ required players are present with probability
$2^{1-|T|}$.
\end{proof}

Applying these rules to $(E,r_G)$ gives the \emph{Shapley edge value}
and the \emph{Banzhaf edge value}, respectively,
\[
 \psi_e^{\Sh}(G)=\Sh_e(E,r_G),\qquad
 \psi_e^{\Ba}(G)=\Ba_e(E,r_G),\qquad e\in E.
\]

For a loopless graph and a zero-normalized game, let $E_i$ be
the set of links incident to node $i$. The position value is
\[
 \operatorname{Pos}_i(G)=\frac12\sum_{e\in E_i}\psi_e^{\Sh}(G).
\]
The sum can conceal differences between individual links. We therefore
compare the rankings induced by $\psi^{\Sh}$ and $\psi^{\Ba}$ before
aggregating the payoffs at the nodes.

For each pair of nodes $i,j$, let $i\leftrightarrow_L j$ denote
connection in $(N,L)$. Write $I_e^{ij}(t)$ for the probability
that adding $e$ connects this pair when all other links are
independently available with probability $t$. This is Birnbaum's
importance for two-terminal connectivity
\citep{birnbaum1969,colbourn1987}. The multilinear extension
\citep{owen1972,owen1975} gives
\[
 \psi_e^{\Sh}(G)=\sum_{i<j}d_{ij}\int_0^1 I_e^{ij}(t)\,dt,
 \qquad \psi_e^{\Ba}(G)=\sum_{i<j}d_{ij}I_e^{ij}(1/2).
\]
Appendix~A of the supplementary material derives these formulas and relates the integral to
the importance index of \citet{BarlowProschan1975}.

\begin{remark}\label{rem:avail}
Both values average $I_e^{ij}(t)$ over the availability level $t$: Shapley uniformly on $[0,1]$ and Banzhaf at $t=1/2$. More generally, for a probability measure $\mu$ on $[0,1]$ let $\psi_e^{\mu}(G)=\sum_{i<j}d_{ij}\int_0^1 I_e^{ij}(t)\,d\mu(t)$. As $t\to1$, $I_e^{ij}(t)$ tends to one if $e$ is a bridge separating $i$ and $j$ and to zero otherwise, and it is of order $1-t$ when $e$ does not by itself separate $i$ and $j$ but belongs to an inclusion-minimal two-link cut separating them. Indeed, if $k$ links individually form such a cut with $e$, the $k$ configurations with only one of these links missing from $E\setminus\{e\}$ contribute $k(1-t)t^{|E|-2}$. Configurations with two or more other links unavailable contribute $O((1-t)^2)$.
\end{remark}

\section{Axiomatic characterizations of edge values}
\label{sec:axioms}

We characterize the Shapley and Banzhaf edge values
directly on communication situations using two graph
operations, link deletion and contraction. Throughout
this section, the underlying TU game $v$ is arbitrary
unless otherwise stated. Both characterizations also
hold when the domain is restricted to the weighted
connectivity model.

\subsection{Deletion and contraction}
\label{sec:reductions}

Let $G=(N,v,E)$ and $F\subseteq E$. If all links in $F$ are
unavailable, deletion gives $G-F=(N,v,E\setminus F)$.
If all are available, the players in each component of $(N,F)$
can act as a single node. Contracting $F$ then gives
\[
 G/F=(N_F,v_F,E\setminus F),\qquad N_F=N/F.
\]

Surviving links retain their labels and join the components
containing their original endpoints. To avoid counting worth
already available within each component, set

\[
 v_F(S)=v\Bigl(\bigcup_{C\in S}C\Bigr)-\sum_{C\in S}v(C),
 \qquad S\subseteq N_F.
\]
In particular, $v_F$ is zero-normalized. This construction
applies to arbitrary sets of links, including disconnected
sets and sets containing loops. For $F=\{f\}$, we write
$G-f$ and $G/f$.

\begin{proposition}
\label{prop:contraction}
For every $F\subseteq E$ and $L\subseteq E\setminus F$,
\begin{align}
 r_{G-F}(L)&=r_G(L),\label{eq:deletion}\\
 r_{G/F}(L)&=r_G(L\cup F)-r_G(F).\label{eq:contraction}
\end{align}
Moreover, in the weighted connectivity model, $G/F$ is again
a weighted connectivity situation, with demands
\[
 d^F_{CD}=\sum_{i\in C}\sum_{j\in D}d_{ij},
 \qquad C,D\in N_F,\quad C\ne D.
\]
\end{proposition}

\begin{proof}
Deletion leaves $(N,L)$ unchanged. The components of $(N_F,L)$ correspond to those of $(N,L\cup F)$ by taking unions. Summing $v_F$ over them gives $v^{L\cup F}(N)-v^F(N)=r_G(L\cup F)-r_G(F)$. For pairwise demands the subtraction cancels exactly the pairs within each $F$-component, leaving the stated cross-component demands.
\end{proof}

\subsection{Characterizations on communication situations}
\label{sec:graphaxioms}

Deletion changes the set of links, and contraction may also change
the set of nodes. We therefore define a link allocation rule on
communication situations with varying node sets and at least one
link. For each component $C\in N/E$, $E(C)$ denotes the set of
links with both endpoints in $C$.

\medskip\noindent
\textbf{Component efficiency (CE).}
The links in each component share the additional worth generated
within that component. For every $C\in N/E$,
\[
 \sum_{e\in E(C)}\psi_e(G)=v(C)-\sum_{i\in C}v(\{i\}).
\]

\medskip\noindent
\textbf{Balanced link deletion (BLD).}
Deleting either of two links has the same effect on the payoff
of the other. For distinct $e,f\in E$,
\[
 \psi_e(G)-\psi_e(G-f)=\psi_f(G)-\psi_f(G-e).
\]

\medskip\noindent
\textbf{Single-link calibration (SLC).}
If the network has just one link, it receives the entire additional worth.
If $E=\{e\}$ and $e$ has endpoints $i$ and $j$, then
\[
 \psi_e(G)=
 \begin{cases}
 v(\{i,j\})-v(\{i\})-v(\{j\}),&i\ne j,\\
 0,&i=j.
 \end{cases}
\]

\medskip\noindent
\textbf{Balanced deletion--contraction (BDC).}
Fix two distinct links $e$ and $f$. The payoff of $e$ is the
average of its payoff when $f$ is deleted and its payoff when
$f$ is contracted. Thus
\[
 \psi_e(G)=\tfrac12\bigl[\psi_e(G-f)+\psi_e(G/f)\bigr].
\]

\begin{theorem}\label{thm:graphaxioms}
On the domain of communication situations with a
nonempty set of labeled links, allowing parallel
links and loops, $\psi^{\Ba}$ is the unique rule
satisfying SLC and BDC. The two axioms are logically
independent. The characterization and the independence
result also hold on the subclass of weighted connectivity
situations with nonnegative demands.
\end{theorem}

\begin{proof}
Single-link calibration follows directly from
\eqref{eq:edgegame} and the one-player normalization.
For distinct links $e,f\in E$, partition the coalitions of $E\setminus\{e\}$ into those that exclude $f$ and those that include $f$. Both classes are equally likely under the
probabilistic Banzhaf value. By
Proposition~\ref{prop:contraction}, the corresponding
marginal contributions are those of $e$ in the edge
games associated with $G-f$ and $G/f$, respectively.
Hence,
\[
 \psi_e^{\Ba}(G)
 =
 \frac{1}{2}\psi_e^{\Ba}(G-f)
 +
 \frac{1}{2}\psi_e^{\Ba}(G/f),
\]
which establishes BDC.

Uniqueness follows by induction on $|E|$.
SLC determines the payoff in every single-link
situation, while BDC determines each payoff in
larger networks from two situations with one
fewer link.

\emph{Independence.}
The zero rule satisfies BDC but violates SLC
on a single link with unit demand between its endpoints.
Now consider the rule that satisfies SLC on one-link
networks and assigns zero otherwise. On two disjoint links
$e,f$ with unit demand only between the endpoints of $e$,
it assigns zero to $e$ but gives it one after either deleting
or contracting $f$. Thus BDC fails.

The counterexamples use nonnegative demands. Deletion and
contraction preserve this subclass, so the induction argument
also applies within it.
\end{proof}

\begin{proposition}\label{prop:shapley}
On both domains of Theorem~\ref{thm:graphaxioms}, CE and BLD uniquely characterize the Shapley edge value and are independent.
\end{proposition}
\begin{proof}
For each $C\in N/E$, define $r_C(L)=v^L(C)-\sum_{i\in C}v(\{i\})$ for $L\subseteq E$.
Since $r_G=\sum_{C\in N/E}r_C$ and every link outside $E(C)$ is null in $r_C$, linearity, efficiency and the null-player property of the Shapley value give
\[
 \sum_{e\in E(C)}\psi_e^{\Sh}(G)=r_C(E)=v(C)-\sum_{i\in C}v(\{i\}).
\]
Thus CE holds. By \eqref{eq:deletion}, deleting $f$ restricts the edge game to $E\setminus\{f\}$. Hence BLD follows from balanced contributions \citep{myerson}.

For uniqueness, let $\psi$ and $\varphi$ satisfy CE and BLD, and write $\delta_e(G)=\psi_e(G)-\varphi_e(G)$. We proceed by induction on $|E|$. If $|E|=1$, CE determines the sole payoff, which is zero for a loop. Suppose $|E|\geq2$ and the rules agree on all situations with fewer links. For distinct $e,f\in E$, subtracting the two BLD identities gives
\[
 \delta_e(G)-\delta_f(G)=\delta_e(G-f)-\delta_f(G-e)=0,
\]
where the last equality follows from the induction hypothesis. Thus all links have the same difference $c$. Summing CE over the components for each rule gives $|E|c=0$, so $c=0$. This argument also shows that global efficiency suffices when BLD holds for all pairs. With CE, one may impose BLD only within components. The same induction then gives a common difference $c_C$ on each nonempty $E(C)$, and CE yields $|E(C)|c_C=0$.

The zero rule satisfies BLD but violates CE on a single link of unit worth. Sharing each component gain equally among its links satisfies CE. On a two-link path with endpoint demands of one and two on the respective links and zero otherwise, the two sides of BLD are $3/2-1$ and $3/2-2$. Both examples and the induction apply to nonnegative pairwise demands.
\end{proof}

\begin{example}\label{ex:deletioncontraction}
Consider the section of Line~2 of the Madrid Metro shown in
Figure~\ref{fig:deletionpath}, part of the network studied in
Section~\ref{sec:madrid}. Number Banco de Espa\~na, Sevilla
and Sol in that order. With illustrative demands $d_{12}=1$,
$d_{23}=2$ and $d_{13}=3$, the singleton coalitions of links have worths one
and two, respectively, and the two links together
generate a worth of six.

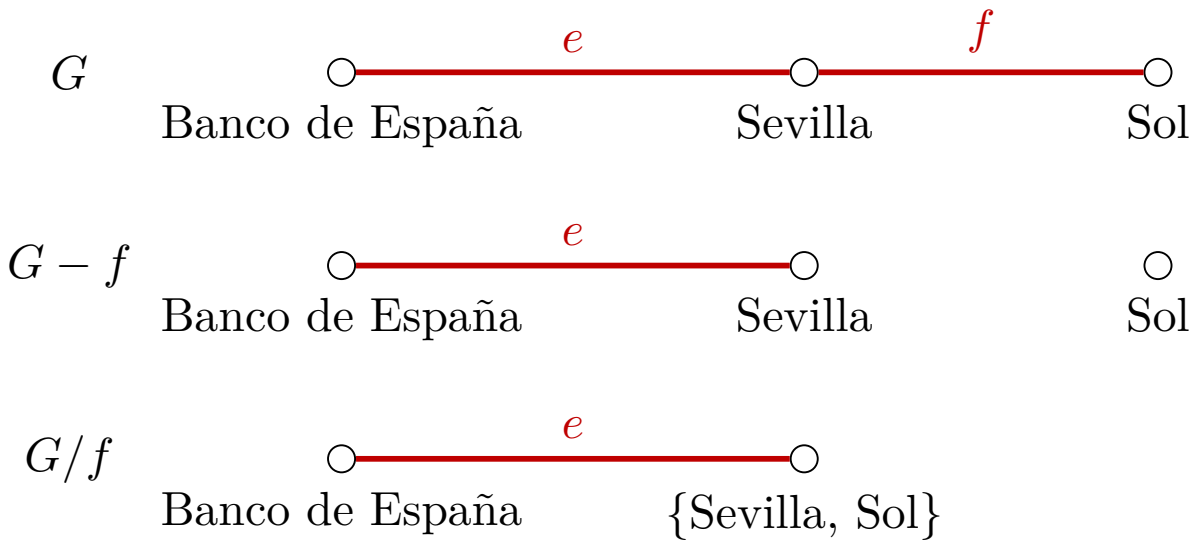
\begin{figure}[!htbp]\centering
\scalebox{0.9}{\begin{tikzpicture}[every node/.style={font=\small},
 station/.style={circle,draw,fill=white,inner sep=2pt}]
\foreach \k/\graphname in {0/G,1/G-f,2/{G/f}}{
 \begin{scope}[yshift={-1.42cm*\k}]
 \node at (-2,0) {$\graphname$};
 \node[station,label=below:{Banco de Espa\~na}] (a) at (0,0) {};
 \ifnum\k=2
 \node[station,label=below:{\{Sevilla, Sol\}}] (b) at (3.4,0) {};
 \else
 \node[station,label=below:Sevilla] (b) at (3.4,0) {};
 \node[station,label=below:Sol] (c) at (6,0) {};
 \ifnum\k=0 \draw[red!75!black,very thick] (b)--node[above]{$f$}(c);\fi
 \fi
 \draw[red!75!black,very thick] (a)--node[above]{$e$}(b);
 \end{scope}}
\end{tikzpicture}}
\caption{Deleting and contracting the Sevilla--Sol link on Line~2.}
\label{fig:deletionpath}
\end{figure}

Deleting $f$ leaves $e$ with worth one. Contracting $f$ merges
Sevilla and Sol, so $e$ now serves demand $d_{12}+d_{13}=4$.
Applying SLC and BDC to each link gives
\[
 \psi_e^{\Ba}(G)=(1+4)/2=5/2,\qquad
 \psi_f^{\Ba}(G)=(2+5)/2=7/2.
\]
For Shapley, CE fixes the sum at six and BLD requires
$\psi_e^{\Sh}(G)-1=\psi_f^{\Sh}(G)-2$. The resulting allocation
is again $(5/2,7/2)$, as expected for a two-player game.
\end{example}

\section{Null links, link interactions and convexity}
\label{sec:graphical}

We now restrict attention to weighted connectivity games with
nonnegative demands. A link may contribute nothing when all the
other links are available and still be essential to a smaller
coalition. This distinction underlies the convexity criterion in
Section~\ref{sec:convexity}.

We identify a path with its set of
links whenever convenient. A path is simple if it visits
each node at most once. Unless otherwise stated, all cycles
are simple, with two distinct parallel links forming a cycle
of length two.

\subsection{Null links}

A link $e\in E$ is \emph{null} if
\[
 r_G(L\cup\{e\})=r_G(L),
 \qquad L\subseteq E\setminus\{e\}.
\]
To check this condition, it suffices to look at the simple paths
that serve positive demand. In Example~B.1 of the supplementary material, the Sol--Sevilla bridge is null because neither route from Sol to Callao uses it.

\begin{theorem}\label{thm:nullgraph}
For each $e\in E$, the following statements are equivalent:
\begin{enumerate}
\item $e$ is null.
\item $\psi_e^{\Sh}(G)=0$.
\item $\psi_e^{\Ba}(G)=0$.
\item No simple path containing $e$ connects a pair of nodes
      $i,j$ with $d_{ij}>0$.
\end{enumerate}
\end{theorem}
\begin{proof}
Every marginal contribution is nonnegative, and both rules give
positive weight to every coalition of the other links. Either
value therefore vanishes exactly when all marginal contributions
vanish.

If adding $e$ increases worth, it connects two previously
disconnected nodes $i,j$ with $d_{ij}>0$. Every simple path
between them in the enlarged coalition must contain $e$.
Conversely, if a simple path $P$ between such nodes contains
$e$, take $L=P\setminus\{e\}$. Adding $e$ reconnects the
two nodes, increasing worth by at least $d_{ij}$.
\end{proof}

\subsection{Complementarity and substitution between links}
\label{sec:interaction}

For distinct $e,f\in E$ and $L\subseteq E\setminus\{e,f\}$,
the change in the marginal contribution of $e$ when $f$
becomes available is captured by the discrete second difference
\[
 D_{ef}r_G(L)=r_G(L\cup\{e,f\})-r_G(L\cup\{e\})
 -r_G(L\cup\{f\})+r_G(L).
\]
By symmetry, this expression also measures the change in
the marginal contribution of $f$ when $e$ becomes available.

The links $e$ and $f$ are said to be \emph{complements}
relative to $L$ if $D_{ef}r_G(L)>0$ and \emph{substitutes}
relative to $L$ if $D_{ef}r_G(L)<0$. If $D_{ef}r_G(L)=0$,
neither link affects the marginal contribution of the other.

Contracting $L$ reduces the calculation to the empty coalition.
By Proposition~\ref{prop:contraction},
\[
 D_{ef}r_G(L)=D_{ef}r_{G/L}(\emptyset).
\]
Here $d^L_{XY}$ denotes the total demand between distinct components
$X$ and $Y$ of $(N,L)$. Only the endpoints of $e$ and $f$ in $G/L$
and the demands between them enter the calculation.

\begin{theorem}
\label{thm:interaction}
Let $e,f\in E$ be distinct links and let
$L\subseteq E\setminus\{e,f\}$. The second difference
$D_{ef}r_G(L)$ is determined by the relative position
of $e$ and $f$ in the contracted situation $G/L$:
\begin{enumerate}
\item If either link is a loop or the links have no common
endpoint, then
\[
 D_{ef}r_G(L)=0.
\]
\item If the links form a path $X$--$Y$--$Z$ on three
distinct nodes, then
\[
 D_{ef}r_G(L)=d^L_{XZ}.
\]
\item If the links are parallel between distinct nodes
$X$ and $Y$, then
\[
 D_{ef}r_G(L)=-d^L_{XY}.
\]
\end{enumerate}
\end{theorem}
\begin{proof}
By Proposition~\ref{prop:contraction},
\[
 D_{ef}r_G(L)=
 r_{G/L}(\{e,f\})
 -r_{G/L}(\{e\})
 -r_{G/L}(\{f\}).
\]

If either link is a loop, its marginal contribution
is always zero. If the links have no common endpoint,
they connect disjoint pairs of components, so their
joint worth equals the sum of their individual
worths. In both cases, $D_{ef}r_G(L)=0$.

Suppose that $e$ and $f$ form the path
$X$--$Y$--$Z$. Together, they connect all three
components. Hence,
\[
 D_{ef}r_G(L)
=
 (d^L_{XY}+d^L_{YZ}+d^L_{XZ})
 -d^L_{XY}-d^L_{YZ}=d^L_{XZ}.
\]

Finally, if $e$ and $f$ are parallel links between
$X$ and $Y$, either link alone establishes the same
connection as both links together. Consequently,
\[
 D_{ef}r_G(L)
 =d^L_{XY}-d^L_{XY}-d^L_{XY}
 =-d^L_{XY}.
\]
\end{proof}

\begin{figure}[!htbp]\centering
\scalebox{0.9}{\begin{tikzpicture}[
 every node/.style={font=\small},
 v/.style={circle,draw,fill=white,inner sep=2.2pt},
 y=0.84cm,elink/.style={blue!75!black,very thick},
 flink/.style={red!75!black,very thick}]
\begin{scope}
 \node[v,label=below:$X$] (x) at (0,0) {};
 \node[v,label=above:$Y$] (y) at (2,1.1) {};
 \node[v,label=below:$Z$] (z) at (4,0) {};
 \draw[elink] (x)--node[above left]{$e$}(y);
 \draw[flink] (y)--node[above right]{$f$}(z);
 \node at (2,-.92) {(a) Two-link path};
 \node at (2,-1.42) {$D_{ef}r_G(L)=d^L_{XZ}$};
\end{scope}
\begin{scope}[xshift=6cm]
 \node[v,label=below:$X$] (x) at (.5,.5) {};
 \node[v,label=below:$Y$] (y) at (3.5,.5) {};
 \draw[elink] (x) to[bend left=35] node[above]{$e$}(y);
 \draw[flink] (x) to[bend right=35] node[below]{$f$}(y);
 \node at (2,-.92) {(b) Parallel links};
 \node at (2,-1.42) {$D_{ef}r_G(L)=-d^L_{XY}$};
\end{scope}
\begin{scope}[yshift=-3.25cm]
 \node[v,label=below:$X$] (x) at (0,0) {};
 \node[v,label=below:$Y$] (y) at (1.5,0) {};
 \node[v,label=below:$Z$] (z) at (2.5,0) {};
 \node[v,label=below:$W$] (w) at (4,0) {};
 \draw[elink] (x)--node[above]{$e$}(y);
 \draw[flink] (z)--node[above]{$f$}(w);
 \node at (2,-.92) {(c) Disjoint links};
 \node at (2,-1.42) {$D_{ef}r_G(L)=0$};
\end{scope}
\begin{scope}[xshift=6cm,yshift=-3.25cm]
 \node[v,label=below:$X$] (x) at (.5,0) {};
 \node[v,label=below:$Y$] (y) at (3.5,0) {};
 \draw[elink] (x)--node[above]{$e$}(y);
 \draw[flink] (y) .. controls +(1,1) and +(-1,1) .. node[right=7pt]{$f$}(y);
 \node at (2,-.92) {(d) A loop};
 \node at (2,-1.42) {$D_{ef}r_G(L)=0$};
\end{scope}
\end{tikzpicture}}
\caption{Interaction between $e$ and $f$ after contracting $L$.
Each node represents a component of $(N,L)$.}\label{fig:interaction}
\end{figure}
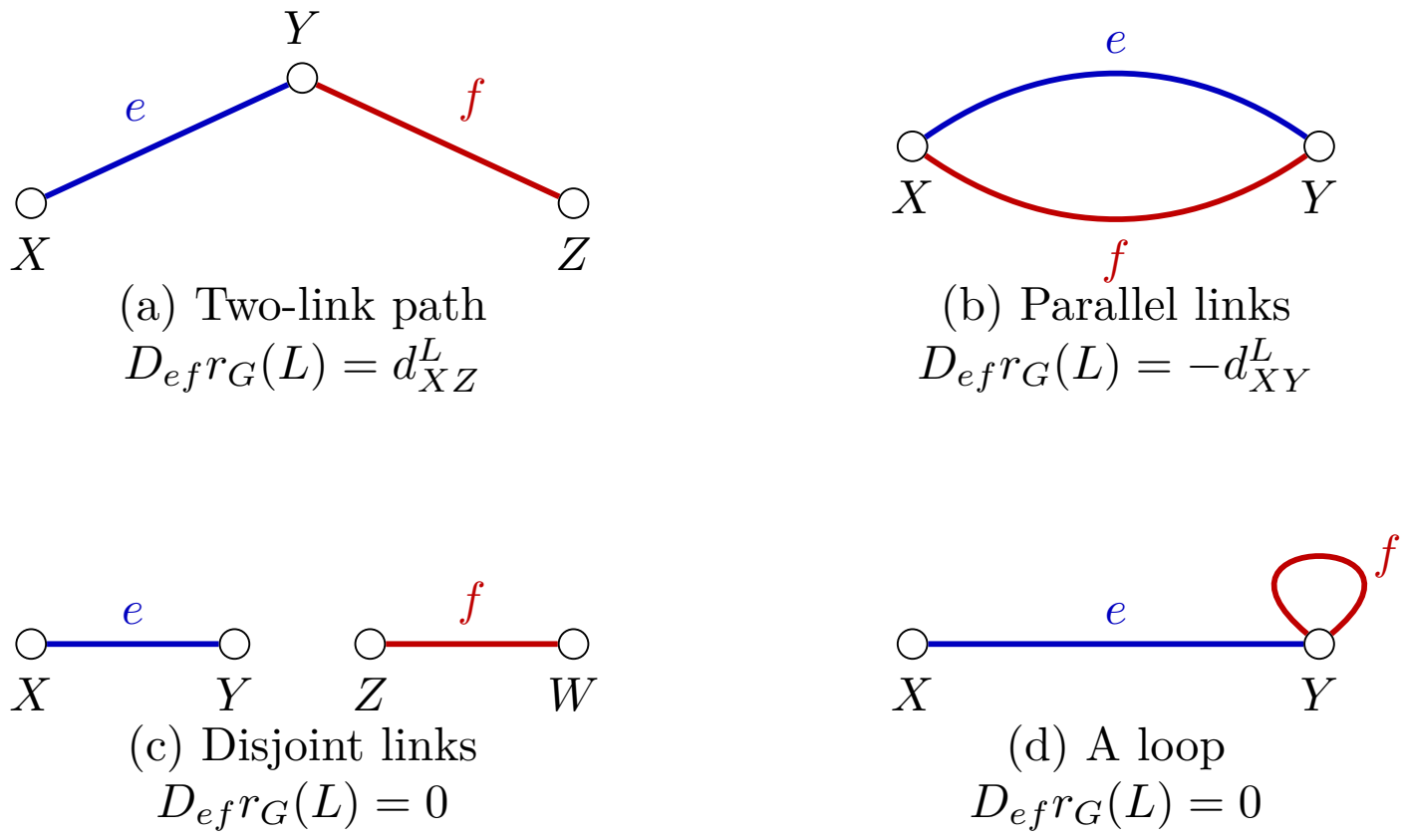

Theorem~\ref{thm:interaction} distinguishes the role
of network structure from that of demand in determining
link interactions, a distinction also relevant in
network reliability \citep{borgonovo2010}.
As illustrated in Figure~\ref{fig:interaction}, the
relative positions of the links after contraction
determine whether complementarity or substitution
is possible, while the aggregate demand between the
corresponding components determines the magnitude
of the interaction. A two-link path may give rise
to complementarity, whereas parallel links may act
as substitutes. Disjoint links and configurations
involving a loop always yield zero interaction.

\subsection{Convexity of the edge game}
\label{sec:convexity}

An edge game is convex if the marginal contribution
of each link $e\in E$ is nondecreasing with respect to coalition
inclusion, that is,
\[
 r_G(L\cup\{e\})-r_G(L)
 \leq r_G(K\cup\{e\})-r_G(K),
 \qquad L\subseteq K\subseteq E\setminus\{e\}.
\]
Adding the links of $K\setminus L$ one at a time shows that
this condition is equivalent to $D_{ef}r_G(L)\geq 0$ for every
pair of distinct links $e,f\in E$ and every
$L\subseteq E\setminus\{e,f\}$.

Only pairs with positive demand that are connected in the full
network can contribute to coalition worth. Write
\[
 \mathcal D=\bigl\{\{i,j\}\subseteq N:
 i\ne j,\ d_{ij}>0,\ i\leftrightarrow_E j\bigr\}.
\]

The key observation is that a nonbridge contributes nothing when
added last. In a convex game a link's marginal contribution is
largest when it is added last. Since all marginal contributions
here are nonnegative, convexity forces every nonbridge to be null.

\begin{theorem}
\label{thm:fixedconvex}
Let $G=(N,v,E)$ be a weighted connectivity situation
with nonnegative demands. The following statements
are equivalent.
\begin{enumerate}
 \item The edge game $(E,r_G)$ is convex.

 \item Every pair $\{i,j\}\in\mathcal D$ is joined
 by a unique simple path in $(N,E)$.

 \item Every non-null link is a bridge.

 \item There exists a family of simple paths
 $(P_{ij})_{\{i,j\}\in\mathcal D}$, where $P_{ij}$
 connects $i$ and $j$, such that
 \[
  r_G=
  \sum_{\{i,j\}\in\mathcal D}
  d_{ij}u_{P_{ij}}.
 \]

 \item All Harsanyi dividends of the edge game
 are nonnegative, that is,
 \[
  \Delta_{r_G}(L)\geq0,
  \qquad \emptyset\ne L\subseteq E.
 \]
\end{enumerate}
\end{theorem}
\begin{proof}
\emph{(1) implies (3).}
Suppose that $r_G$ is convex and let $e\in E$ be a link
that is not a bridge. Removing $e$ from the full network
leaves its connected components unchanged. Hence, for every
$L\subseteq E\setminus\{e\}$,
\[
 0\leq r_G(L\cup\{e\})-r_G(L)
 \leq r_G(E)-r_G(E\setminus\{e\})=0,
\]
where the first inequality follows from monotonicity and
the second from convexity. Consequently, every marginal
contribution of $e$ is zero, so $e$ is null.

\emph{(3) implies (2).}
Suppose that two distinct simple paths $P$ and $Q$ join some
pair $\{i,j\}\in\mathcal D$. Choose a link $e\in P\setminus Q$.
Since $P$ connects a pair of nodes with positive demand,
Theorem~\ref{thm:nullgraph} implies that $e$ is non-null.
However, the two parts of $P\setminus\{e\}$, together with
$Q$, provide a connection between the endpoints of $e$
without using $e$. Thus, $e$ is not a bridge, contradicting
(3).

\emph{(2) implies (4).}
For each relevant pair $\{i,j\}\in\mathcal D$, let $P_{ij}$
be its unique simple path. A coalition $L\subseteq E$
connects $i$ and $j$ if and only if $P_{ij}\subseteq L$.
Consequently,
\[
 r_G(L)=
 \sum_{\{i,j\}\in\mathcal D}d_{ij}u_{P_{ij}}(L),
 \qquad L\subseteq E,
\]
which establishes (4).

\emph{(4) implies (5).}
By uniqueness of the unanimity representation,
\[
 \Delta_{r_G}(L)=
 \sum_{\substack{\{i,j\}\in\mathcal D\\P_{ij}=L}}
 d_{ij}\geq 0,
 \qquad \emptyset\ne L\subseteq E.
\]

\emph{(5) implies (1).}
Every unanimity game is convex, and convexity is preserved
under nonnegative linear combinations. Hence, the
nonnegativity of the Harsanyi dividends implies that
$r_G$ is convex.
\end{proof}

For general TU games, the nonnegativity of the Harsanyi
dividends is sufficient but not necessary for convexity.
Theorem~\ref{thm:fixedconvex} shows that these two properties
are equivalent within the weighted connectivity model.
Moreover, the presence of cycles does not preclude convexity:
the edge game is convex if and only if every link belonging
to a cycle is null.

\citet{nouweland1991} show that on a cycle-free communication
graph the arc game inherits convexity from the underlying game.
In our model, $v$ is convex for every demand vector because it is a
nonnegative linear combination of unanimity games on pairs.
Theorem~\ref{thm:fixedconvex} identifies exactly which demands preserve
convexity of the edge game on a graph that may contain cycles.

A related question concerns the payoffs of the nodes.
\citet{slikker2005b} studies allocation schemes under which adding
links cannot reduce any node's payoff. Our convexity criterion
concerns how adding links affects the marginal contribution of
another link.

If convexity is required for \emph{every} nonnegative demand vector,
any cycle of length at least two becomes an obstruction.

\begin{corollary}
\label{cor:convex}
On a loopless undirected graph with labeled links, the
edge game is convex for every nonnegative demand vector
if and only if the graph is a forest.
\end{corollary}
\begin{proof}
If the graph is a forest, every connected pair of nodes
is joined by a unique simple path. Hence, convexity follows
from Theorem~\ref{thm:fixedconvex}(2), regardless of the
demand vector.

Conversely, suppose that the graph contains a cycle.
Assign unit demand to a pair of distinct nodes on the
cycle and zero demand to all other pairs. Since the cycle
provides two distinct simple paths connecting these nodes,
condition (2) of Theorem~\ref{thm:fixedconvex} is violated.
Thus, the edge game is not convex for this demand vector.
\end{proof}

For a fixed demand vector, convexity can be checked
directly from the bridges of the network, without
enumerating coalitions or computing second differences.

\begin{corollary}
\label{cor:recognition}
Let $E_{\mathrm{br}}\subseteq E$ denote the set of
bridges of $(N,E)$, and let
$H=(N,E_{\mathrm{br}})$ be the forest obtained by keeping all
nodes and only the bridges. Nodes incident to no bridge are
isolated in $H$. The edge game is convex if and only if, for every
$\{i,j\}\in\mathcal{D}$, nodes $i$ and $j$ belong
to the same connected component of $H$.
\end{corollary}
\begin{proof}
Fix $\{i,j\}\in\mathcal D$ and choose a simple $i$--$j$ path $P$.
If any link of $P$ is a nonbridge, deleting it leaves $i$ and $j$
connected, so there is another simple path. If every link of $P$
is a bridge, deleting any one of them separates $i$ from $j$.
Every $i$--$j$ path must then contain all of $P$, so $P$ is the
unique simple path. Such a path exists in $H$ exactly when $i$
and $j$ belong to the same component of $H$. Apply
Theorem~\ref{thm:fixedconvex}(2).
\end{proof}

Corollary~\ref{cor:recognition} yields a linear-time
procedure for testing convexity. Let $n=|N|$, $m=|E|$,
and let $q$ denote the number of unordered pairs of
nodes with positive demand. Assuming an adjacency-list
representation of the network, its connected components
and bridges can be identified in $O(n+m)$ time using
depth-first search \citep{tarjan1974}. To accommodate
parallel links, the search distinguishes links by their
labels, ignoring only the specific link through which
each nonroot node was reached when examining links
to its parent. The connected components of the spanning
forest $H$ can then be determined within the same
time bound.

Once each node has been assigned its component
identifier in both graphs, testing whether a pair of
nodes is connected in $(N,E)$ but disconnected in $H$
takes constant time. Thus, if demands are provided as
a list of positive-demand pairs, convexity can be tested
in $O(n+m+q)$ time. For a full demand matrix, the
corresponding time complexity is $O(n^2+m)$.

In particular, convexity depends only on the support
of the demand vector. For a fixed network, the component
identifiers can be reused across different demand
scenarios, reducing the cost of each subsequent test
to $O(q)$ when demands are supplied as a list.

\begin{corollary}
\label{cor:convexvalues}
Under the equivalent conditions of
Theorem~\ref{thm:fixedconvex}, let $P_{ij}$ denote the
unique simple path connecting each pair
$\{i,j\}\in\mathcal D$. For every $e\in E$,
\begin{align}
 \psi_e^{\Sh}(G)&=
 \sum_{\substack{\{i,j\}\in\mathcal D\\e\in P_{ij}}}
 \frac{d_{ij}}{|P_{ij}|},
 \label{eq:shapleyuniquepath}\\
 \psi_e^{\Ba}(G)&=
 \sum_{\substack{\{i,j\}\in\mathcal D\\e\in P_{ij}}}
 2^{1-|P_{ij}|}d_{ij}.
 \label{eq:banzhafuniquepath}
\end{align}
Consequently, $\psi_e^{\Sh}(G)\geq\psi_e^{\Ba}(G)$, with
equality if and only if every path $P_{ij}$ containing $e$
has at most two links.
\end{corollary}
\begin{proof}
The expressions follow from Proposition~\ref{prop:unanimity}
and the unanimity representation in
Theorem~\ref{thm:fixedconvex}(4). For every integer $k\geq1$,
\[
 \frac{1}{k}\geq 2^{1-k},
\]
with equality if and only if $k\in\{1,2\}$. Since all demands
associated with pairs in $\mathcal D$ are strictly positive,
the comparison and the equality condition follow term
by term.
\end{proof}

For a demand served by a unique path of length $k$, each link is
pivotal precisely when the other $k-1$ links on the path are already
available. In a random ordering each link has probability $1/k$
of being last on the path. Under independent availability with
probability $1/2$, the other $k-1$ links are all available with
probability $2^{1-k}$. These probabilities agree for $k=1,2$ and
differ for every longer path.

The formulas in Corollary~\ref{cor:convexvalues} give an exact
algorithm on convex games. Root each tree of the bridge forest $H$
and record the parent and depth of every node. For each
$\{i,j\}\in\mathcal D$, trace the deeper node back to the depth of
the other. Then trace both back until they meet. The links traversed
form $P_{ij}$. Once its length $k$ is known, add $d_{ij}/k$ and
$2^{1-k}d_{ij}$ to the respective scores of every link on this path.

Including the convexity test, the number of arithmetic and graph
operations is
\[
 O\!\left(n+m+q+\sum_{\{i,j\}\in\mathcal D}|P_{ij}|\right).
\]
Since a simple path has at most $n-1$ links, this is at most
$O(n+m+nq)$. The algorithm never enumerates link coalitions.

\subsection{Graphical reductions and global link interaction}\label{sec:globalinteractionmain}

\begin{example}\label{ex:madridoperations}
Consider the triangle Sol--Gran V\'ia--Callao with
unit demand between every pair of its three stations.
Links $e$, $f$ and $g$ belong to Lines~1, 5 and 3, respectively
(Figure~\ref{fig:madridoperations}). Each link alone is worth one,
and any two connect all three stations.

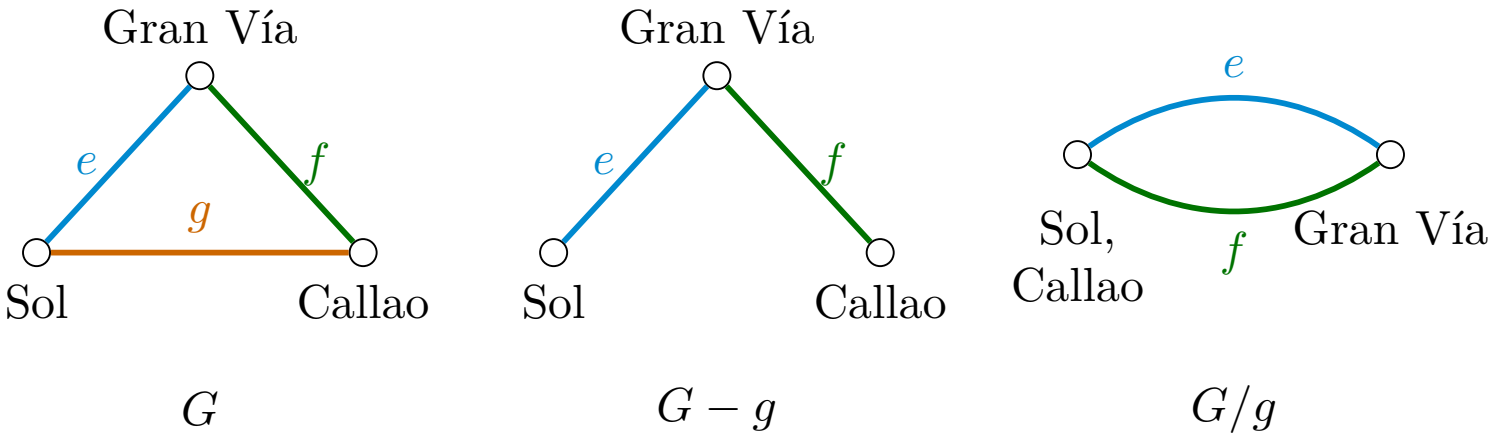
\begin{figure}[!htbp]\centering
\scalebox{0.9}{\begin{tikzpicture}[every node/.style={font=\small},
 station/.style={circle,draw,fill=white,inner sep=2pt}]
\foreach \k/\offset/\graphname in {0/0/G,1/3.8/G-g}{
 \begin{scope}[xshift=\offset cm]
 \node[station,label=below:Sol](s) at (0,0){};
 \node[station,label=above:Gran V\'ia](v) at (1.2,1.3){};
 \node[station,label=below:Callao](c) at (2.4,0){};
 \draw[cyan!70!blue,very thick](s)--node[left]{$e$}(v);
 \draw[green!45!black,very thick](v)--node[right]{$f$}(c);
 \ifnum\k=0 \draw[orange!80!black,very thick](s)--node[above]{$g$}(c);\fi
 \node at (1.2,-1.15){$\graphname$};
 \end{scope}}
\node[station,label={[yshift=-5pt]below:{\shortstack{Sol,\\Callao}}}](u) at (7.65,.72){};
\node[station,label={[yshift=-5pt]below:{Gran V\'ia}}](w) at (9.95,.72){};
\draw[cyan!70!blue,very thick](u) to[bend left=35] node[above]{$e$}(w);
\draw[green!45!black,very thick](u) to[bend right=35] node[below]{$f$}(w);
\node at (8.8,-1.15){$G/g$};
\end{tikzpicture}}
\caption{The Madrid triangle before and after deletion and contraction of $g$.}\label{fig:madridoperations}
\end{figure}

Deleting $g$ leaves a path on which $e$ and $f$ jointly serve the
Sol--Callao demand. Contracting $g$ merges Sol and Callao, so
either remaining link serves both demands to Gran V\'ia. Thus
\[
 D_{ef}r_G(\emptyset)=3-1-1=1,\qquad
 D_{ef}r_G(\{g\})=3-3-3+1=-2.
\]
The same links are complements when $g$ is absent and substitutes
when it is present.

\begin{table}[!htbp]\centering
\caption{Payoffs to each of the two links $e$ and $f$ in the
Madrid triangle and its reductions.}\label{tab:madridoperations}
\begin{tabular}{lcc}\toprule
Situation & Shapley & Banzhaf\\\midrule
$G$ & $1$ & $5/4$\\
$G-g$ & $3/2$ & $3/2$\\
$G/g$ & $1$ & $1$\\\bottomrule
\end{tabular}
\end{table}

Table~\ref{tab:madridoperations} illustrates BDC. Averaging the
two reduced payoffs gives $(3/2+1)/2=5/4$. For Shapley, symmetry
and CE give each link one in $G$. Deleting any link raises the
payoff of each remaining link by $1/2$, consistent with BLD.
\end{example}

Theorem~\ref{thm:interaction} characterizes the interaction
between two links for a given coalition. We now examine
which structural features of the original network allow
two links to act as complements or substitutes as link
availability and demand vary.

\begin{theorem}
\label{thm:globalinteraction}
Fix an underlying graph $(N,E)$, and let $e,f\in E$
be distinct nonloop links.
\begin{enumerate}
\item There exist a nonnegative demand vector and a coalition
$L\subseteq E\setminus\{e,f\}$ such that
$D_{ef}r_G(L)>0$ if and only if there is a simple path
containing both $e$ and $f$.

\item There exist a nonnegative demand vector and a coalition
$L\subseteq E\setminus\{e,f\}$ such that
$D_{ef}r_G(L)<0$ if and only if there is a cycle
containing both $e$ and $f$.
\end{enumerate}
Moreover, if the demand vector is fixed and $d_{ij}>0$
for every pair of distinct nodes $i,j\in N$, both equivalences
remain valid with only the coalition $L$ varying.
\end{theorem}
\begin{proof}
Let $L\subseteq E\setminus\{e,f\}$. By Theorem~\ref{thm:interaction}, a positive difference requires $e,f$ to form a path of two links in $G/L$. Its middle node is a component $K$ of $(N,L)$, and $e$ and $f$ may be attached to different nodes of $K$. Joining these two nodes by a simple path inside $K$ gives a simple path of $G$ that contains $e$ and $f$. A negative difference requires $e,f$ to be parallel in $G/L$, that is, to join the same two components $K_1,K_2$ of $(N,L)$. Joining their endpoints inside $K_1$ and inside $K_2$ by simple paths gives a cycle containing $e$ and $f$. These joining paths may have length zero.

Conversely, let $e,f$ lie on a simple path (respectively, a cycle) $Q$, and let $L$ be the set of the other links of $Q$. Contracting $L$ turns $Q$ into two links in series (respectively, two parallel links), and the links outside $Q$ do not belong to $L$. By \eqref{eq:contraction}, $D_{ef}r_G(L)=D_{ef}r_{G/L}(\emptyset)$. In the first case, one unit of demand between the endpoints of $Q$ and zero elsewhere gives $D_{ef}r_G(L)=1$. In the second case, one unit of demand between the endpoints of $e$ and zero demand elsewhere gives $-1$. If all demands are strictly positive, the same $L$ works: $D_{ef}r_G(L)$ equals the total demand between the two end components of the series pair in the first case, and minus the total demand between $K_1$ and $K_2$ in the second.
\end{proof}

The last part of Theorem~\ref{thm:globalinteraction} can fail when some demands are zero.
To see this, consider the same triangle, but now suppose that
the only positive demand is one unit between Sol and Callao.
Although links $e$ and $f$ are both non-null and
belong to the same cycle, we have
\[
D_{ef}r_G(L)=
\begin{cases}
1, & \text{if } g\notin L,\\
0, & \text{if } g\in L,
\end{cases}
\qquad L\subseteq E\setminus\{e,f\}.
\]
Thus, these two links can act as complements but
never as substitutes under this demand vector.

The cycle criterion also characterizes bridges.

\begin{corollary}\label{cor:bridges}
A nonloop link $e$ is a bridge if and only if
$D_{ef}r_G(L)\geq 0$ for every $f\in E\setminus\{e\}$,
every $L\subseteq E\setminus\{e,f\}$, and every nonnegative
demand vector. If all pairwise demands are strictly positive,
the equivalence holds for the fixed demand vector.
\end{corollary}

\begin{proof}
A nonloop link is a bridge if and only if it belongs to
no cycle. The result therefore follows from
Theorem~\ref{thm:globalinteraction}(2) for every nonloop
link $f\ne e$. If $f$ is a loop, then $D_{ef}r_G(L)=0$
by Theorem~\ref{thm:interaction}.
\end{proof}

A bridge may therefore complement other links but can
never substitute for them. For links belonging to cycles,
whether substitution occurs depends on the distribution
of demand.

\subsection{How demand affects convexity}

\begin{example}
\label{ex:mad-demand}

Figure~\ref{fig:demands} shows five links of the
Madrid Metro. Links $a$ and $b$ connect Banco de Espa\~na
to Sol via Sevilla on Line~2, while links $c$, $d$, and $e$
form a triangle connecting Sol, Gran V\'ia, and Callao. We consider two demand scenarios, each involving a single
pair of stations with unit connectivity demand. The origin
is fixed at Banco de Espa\~na, whereas the destination is
either Sol or Callao.

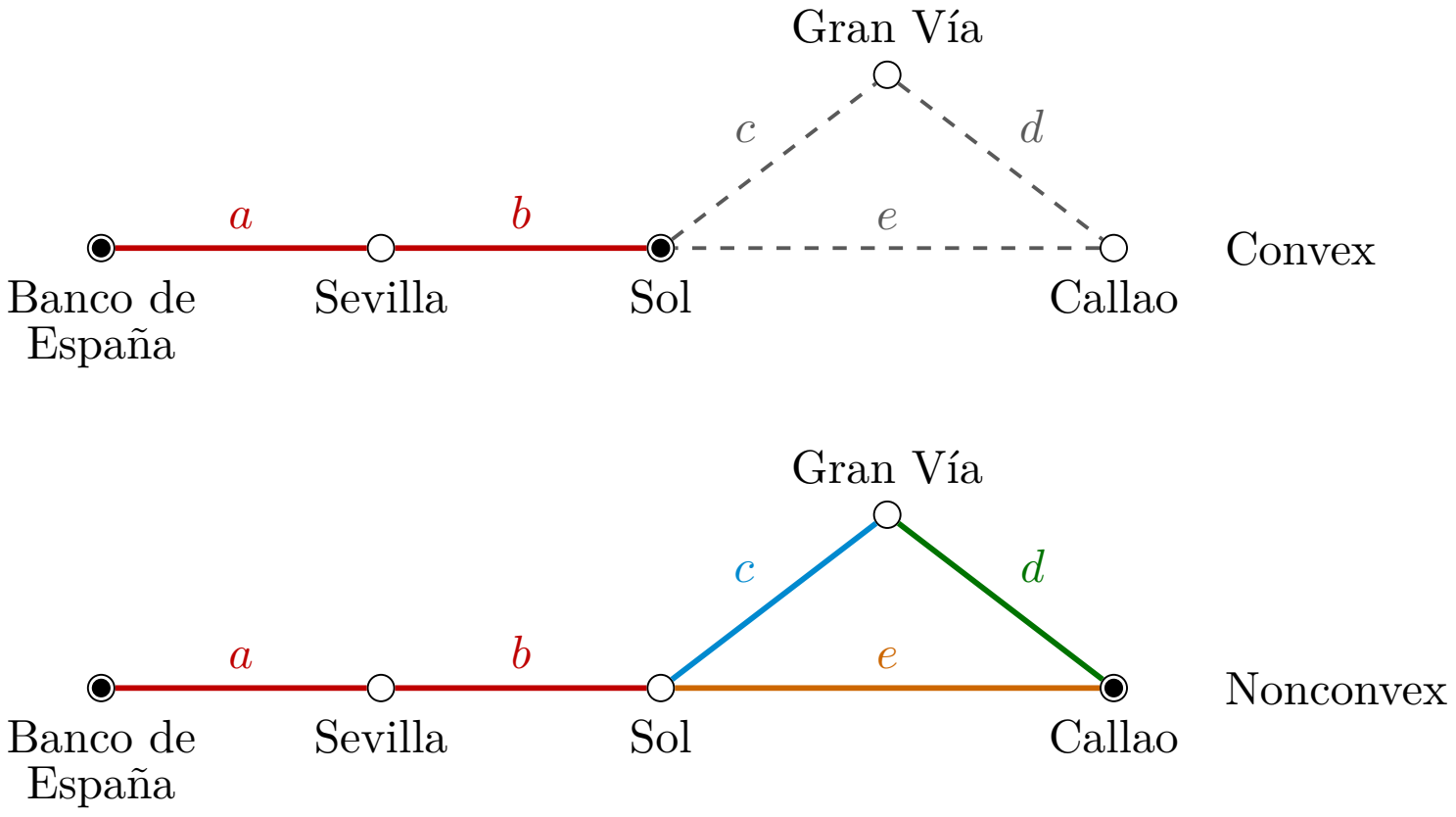
\begin{figure}[!htbp]\centering
\scalebox{0.9}{\begin{tikzpicture}[
 station/.style={circle,draw,fill=white,inner sep=2pt},
 every node/.style={font=\small}]

\foreach \offset/\scenario in {0/1,-3.3/2}{
 \begin{scope}[yshift=\offset cm]

 \node[station,label=below:{\shortstack{Banco de\\Espa\~na}}]
 (a) at (0,0){};
 \node[station,label=below:Sevilla] (b) at (2.1,0){};
 \node[station,label=below:Sol] (s) at (4.2,0){};
 \node[station,label=above:Gran V\'ia] (v) at (5.9,1.3){};
 \node[station,label=below:Callao] (t) at (7.6,0){};

 \draw[red!75!black,very thick]
 (a)--node[above]{$a$}(b)--node[above]{$b$}(s);
 \fill (a) circle (2pt);

 \ifnum\scenario=1\relax
   \draw[black!65,dashed,thick]
   (s)--node[above left]{$c$}(v)
   --node[above right]{$d$}(t)
   --node[above]{$e$}(s);
   \fill (s) circle (2pt);
   \node[anchor=west] at (8.3,0){Convex};
 \else
   \draw[cyan!70!blue,very thick]
   (s)--node[above left]{$c$}(v);
   \draw[green!45!black,very thick]
   (v)--node[above right]{$d$}(t);
   \draw[orange!80!black,very thick]
   (t)--node[above]{$e$}(s);
   \fill (t) circle (2pt);
   \node[anchor=west] at (8.3,0){Nonconvex};
 \fi

 \end{scope}
}
\end{tikzpicture}}
\caption{Two demand scenarios on a fixed communication
network: unit demand between Banco de Espa\~na and Sol
(top) or Callao (bottom). Filled nodes identify the pair
with positive demand, while dashed links represent null links.}
\label{fig:demands}
\end{figure}

\emph{Scenario 1: Sol as the destination.}
The unique simple path connecting Banco de Espa\~na to
Sol consists of links $a$ and $b$. Consequently,
\[
 r_G=u_{\{a,b\}}.
\]
By Theorem~\ref{thm:fixedconvex}, the edge game is convex,
and all three links belonging to the cycle are null.

\emph{Scenario 2: Callao as the destination.}
There are two simple paths connecting Banco de Espa\~na
to Callao. Both contain links $a$ and $b$, followed either
by the direct link $e$ or by the alternative route through
Gran V\'ia consisting of links $c$ and $d$. By
inclusion--exclusion, the edge game can be expressed as
\[
 r_G=u_{\{a,b,e\}}+u_{\{a,b,c,d\}}
     -u_{\{a,b,c,d,e\}}.
\]
All five links are now non-null, since each belongs to
at least one simple path connecting the pair of stations
with positive demand. The existence of two distinct simple
paths implies that the edge game is not convex.
In particular,
\[
 D_{ce}r_G(\{a,b,d\})=-1,
\]
showing that links $c$ and $e$ are substitutes relative
to the coalition $\{a,b,d\}$.

\begin{table}[!htbp]\centering
\caption{Individual link payoffs under the two demand
scenarios, with Banco de Espa\~na as the origin.}
\label{tab:demands}
\begin{tabular}{lcccc}
\toprule
&\multicolumn{2}{c}{Sol}&\multicolumn{2}{c}{Callao}\\
\cmidrule(lr){2-3}\cmidrule(lr){4-5}
Link & Shapley & Banzhaf & Shapley & Banzhaf\\
\midrule
$a,b$ & $1/2$ & $1/2$ & $23/60$ & $5/16$\\
$c,d$ & $0$   & $0$   & $1/20$  & $1/16$\\
$e$   & $0$   & $0$   & $2/15$  & $3/16$\\
\bottomrule
\end{tabular}
\end{table}

Table~\ref{tab:demands} reports the link allocations obtained
by applying the linearity of the Shapley and Banzhaf values
to the preceding unanimity representations.

With Sol as the destination, the two rules coincide on
every link, consistently with Corollary~\ref{cor:convexvalues}.
With Callao as the destination, however, the Shapley edge
value assigns a higher payoff than the Banzhaf edge value
to each bridge, whereas the reverse inequality holds for
every link belonging to the cycle.

Changing just the destination thus makes three previously null
links active and destroys convexity.

\end{example}

\section{Edge values and link rankings on trees}
\label{sec:trees}

On a tree, Corollary~\ref{cor:convexvalues} gives
$\psi_e^{\Sh}(G)\geq\psi_e^{\Ba}(G)$ for every link and every
nonnegative demand vector. To compare two links, however, we need
to know how much of each link's payoff comes from paths of each length.

For unit demand on every pair of a path, both scores increase
toward the center and agree on ties (Proposition~\ref{prop:path}).

\subsection{Universal ranking agreement on trees}
\label{sec:ranking}
We now allow demand to vary. We say that the Shapley and Banzhaf edge values induce
the same \emph{weak ranking} on $G$ if, for every pair
of links $e,f\in E$,
\[
 \psi_e^{\Sh}(G)\geq\psi_f^{\Sh}(G)
 \quad\Longleftrightarrow\quad
 \psi_e^{\Ba}(G)\geq\psi_f^{\Ba}(G).
\]
Thus, ranking agreement requires both strict comparisons
and ties to be preserved.

Call a nonempty simple path $P$ \emph{proper} if $P\subsetneq E$.
If a path uses every link, demand between its endpoints adds the same
amount to every link under a given rule. The amount may differ across
rules, but it cancels from all pairwise comparisons. A proper path
leaves at least one link outside it. Demand on that link lets us
test whether the two rules assign the same weight to the path.

\begin{theorem}
\label{thm:ordinaldirect}
Let $(N,E)$ be a tree with at least two links.
The following statements are equivalent:
\begin{enumerate}
 \item The Shapley and Banzhaf edge values induce
 the same weak ranking for every nonnegative
 demand vector.

 \item For every nonempty simple path $P$ and every
 pair of links $e,f\in E$,
 \[
  \Sh_e(E,u_P)-\Sh_f(E,u_P)
  =
  \Ba_e(E,u_P)-\Ba_f(E,u_P).
 \]

 \item The Shapley and Banzhaf values coincide on
 every unanimity game associated with a proper path,
 that is,
 \[
  \Sh_e(E,u_P)=\Ba_e(E,u_P)
 \]
 for every $e\in E$ and every proper path $P$.
\end{enumerate}
\end{theorem}
\begin{proof}
\emph{(1) implies (2).}
Suppose (2) fails for some path $P$ and links $e\neq f$, and let $A$ and $B$ be the Shapley and Banzhaf differences $\Sh_e(E,u_P)-\Sh_f(E,u_P)$ and $\Ba_e(E,u_P)-\Ba_f(E,u_P)$. Then $A\neq B$, and $A<B$ after interchanging $e$ and $f$ if necessary. Assign unit demand between the endpoints of $P$ and additional demands $x,y\geq0$ between the endpoints of $e$ and $f$, respectively, with zero demand elsewhere. Since paths are unique, the resulting game is
\[
 r_G=u_P+xu_{\{e\}}+yu_{\{f\}}.
\]
By linearity, the two payoff differences become $A+x-y$ and $B+x-y$. Choose $x,y\geq0$ so that $x-y=-(A+B)/2$, which is possible since any real number is a difference of two nonnegative numbers. The differences are now $(A-B)/2<0$ and $(B-A)/2>0$, contradicting (1).

\emph{(2) implies (1).}
Since $r_G=\sum_{i<j}d_{ij}u_{P_{ij}}$, linearity extends (2) to every demand vector. The two rules thus agree on every comparison, including ties.

\emph{Equivalence of (2) and (3).}
By (2), $\Sh_e(E,u_P)-\Ba_e(E,u_P)$ is constant across links. For a proper path, a link outside $P$ receives zero under both rules, so the constant is zero. Conversely, (3) gives (2) for proper paths. If $P=E$, both differences in (2) vanish by symmetry.
\end{proof}

On any single path unanimity game, both rules tie the links on
the path and give zero to the others. Agreement on each such
game separately is therefore automatic. Agreement on \emph{all
nonnegative combinations} of these games is more demanding.
By Theorem~\ref{thm:ordinaldirect}, the payoffs themselves must
coincide on every proper path. By Proposition~\ref{prop:unanimity},
this happens precisely when each proper path has at most two links.

\begin{corollary}
\label{cor:ranking}
Let $(N,E)$ be a tree with at least one link.
The Shapley and Banzhaf edge values induce the same
weak ranking for every nonnegative demand vector if
and only if $(N,E)$ is a star or a path of exactly
three links.
\end{corollary}

\begin{proof}
The result is immediate for a tree with a single link.
Suppose that $|E|\geq 2$. By
Theorem~\ref{thm:ordinaldirect} and
Proposition~\ref{prop:unanimity}, both values induce
the same weak ranking for every nonnegative demand
vector if and only if every proper path has length
at most two.

If the diameter of the tree is at most two, then the
tree is a star and the condition is satisfied.
Otherwise, the tree contains a simple path of length
three. For the condition to hold, this path cannot
be proper and must therefore contain all links of
the tree. Hence, the tree is itself a path of length
three.

Conversely, every proper path in a star or a path
of length three has at most two links. Consequently,
both structures guarantee universal ranking agreement.
\end{proof}

Equality of payoffs for every demand vector is more restrictive.
It holds precisely on stars. Indeed, unit demand on the endpoints
of a three-link path gives each of its links $1/3$ under Shapley
and $1/4$ under Banzhaf. On any nonstar tree with at least four
links, assign demand $7/24$ to the endpoints of a link outside
this path. That link ranks below the three path links under
Shapley and above them under Banzhaf. All other demands can be
made strictly positive and sufficiently small without disturbing
the strict comparisons.

\subsection{Path length and allocation magnitudes}
\label{sec:pathlength}

To isolate the effect of path length, consider a single
unit demand between two nodes whose unique path has
length $k$. By Corollary~\ref{cor:convexvalues}, each
link on the path receives $1/k$ under the Shapley value
and $2^{1-k}$ under the Banzhaf value.

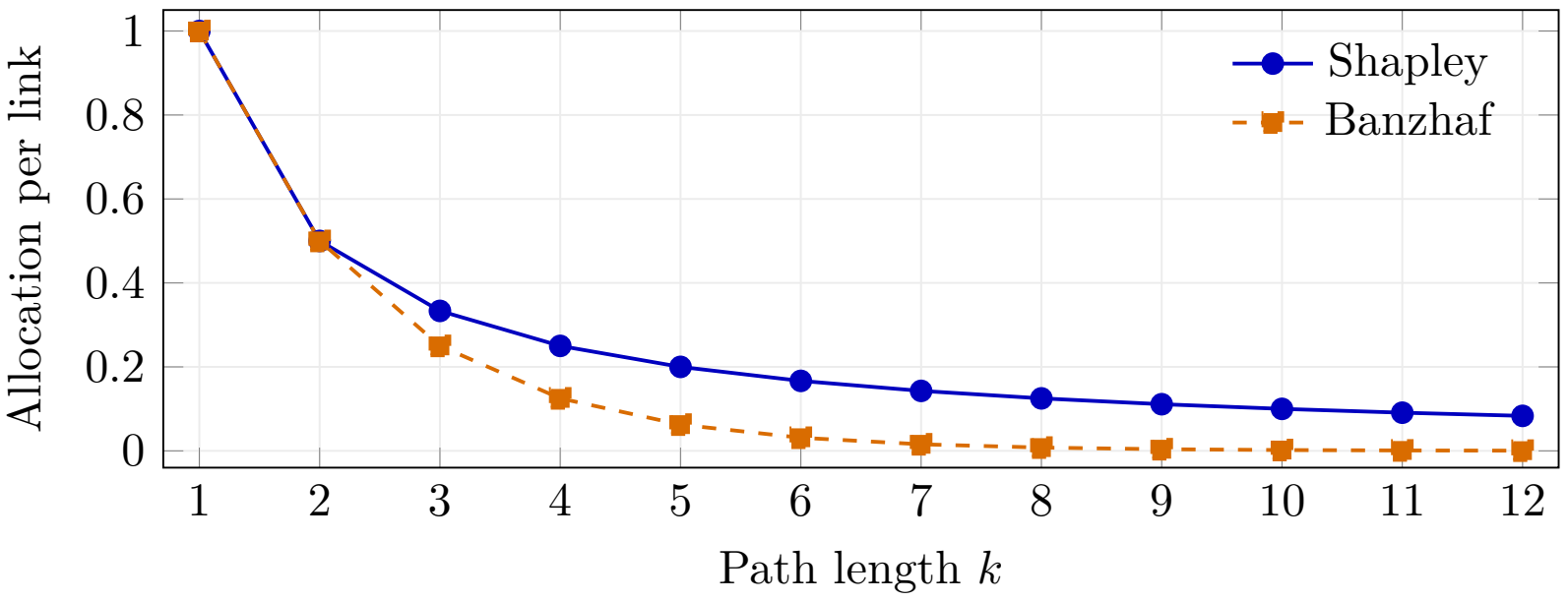
\begin{figure}[!htbp]
\centering
\scalebox{0.9}{\begin{tikzpicture}
\begin{axis}[
 width=0.75\linewidth,
 height=5cm,
 xlabel={Path length $k$},
 ylabel={Allocation per link},
 xmin=0.7,
 xmax=12.3,
 ymin=-0.04,
 ymax=1.05,
 xtick={1,...,12},
 ytick={0,0.2,0.4,0.6,0.8,1},
 legend style={
  draw=none,
  fill=none,
  font=\small
 },
 legend pos=north east,
 tick label style={font=\small},
 label style={font=\small},
 grid=major,
 grid style={gray!15},
 mark size=2pt
]

\addplot[
 blue!75!black,
 thick,
 mark=*,
 domain=1:12,
 samples=12
] {1/x};
\addlegendentry{Shapley}

\addplot[
 orange!85!black,
 thick,
 dashed,
 mark=square*,
 domain=1:12,
 samples=12
] {2^(1-x)};
\addlegendentry{Banzhaf}

\end{axis}
\end{tikzpicture}}
\caption{Shapley and Banzhaf allocations per link
for a unit demand along a path of length $k$.}
\label{fig:pathweights}
\end{figure}

Figure~\ref{fig:pathweights} illustrates how these
allocations vary with path length. While the Shapley
allocation per link decreases inversely with path
length, the Banzhaf allocation decreases exponentially.
The two allocations coincide for $k\in\{1,2\}$,
but their relative difference increases with path length
thereafter.

For a path of length $k$, the ratio of the Banzhaf payoff to
the Shapley payoff is
\[
 \frac{2^{1-k}}{1/k}=\frac{k}{2^{k-1}}.
\]
This is also the sum of the $k$ Banzhaf payoffs for one unit of
demand. For instance, on a three-link path the sum is $3/4$,
and on a six-link path it is $3/16$. The relative weight of long
journeys therefore falls rapidly under Banzhaf. When every station
pair on a line has unit demand, the two rules nevertheless give
the same ordering.

Let $P_n$ be a path with $n\geq 2$ nodes, numbered
consecutively from $1$ to $n$, and let $e_k$ denote
the link connecting nodes $k$ and $k+1$, for
$k=1,\ldots,n-1$.

\begin{proposition}
\label{prop:path}
Let $G=(N,v,E)$ be a weighted connectivity situation
in which $(N,E)=P_n$ and $d_{ij}=1$ for every $i<j$.
Then, for each $k=1,\ldots,n-1$,
\begin{align}
 \psi_{e_k}^{\Sh}(G)
 &=
 \sum_{i=1}^{k}\sum_{j=k+1}^{n}
 \frac{1}{j-i},
 \label{eq:shapleypath}\\
 \psi_{e_k}^{\Ba}(G)
 &=
 4(1-2^{-k})(1-2^{-(n-k)}).
 \label{eq:banzhafpath}
\end{align}
Both edge values are symmetric about the center of the
path and increase strictly from either end toward the
central link or pair of central links. When $n$ is odd,
the two central links receive equal payoffs.
Consequently, both values induce the same weak ranking
of the links.
\end{proposition}
\begin{proof}
The pairs using $e_k$ satisfy $i\le k<j$. Corollary~\ref{cor:convexvalues} gives the first sum and, for Banzhaf, the product $\bigl(\sum_{a=0}^{k-1}2^{-a}\bigr)\bigl(\sum_{b=0}^{n-k-1}2^{-b}\bigr)$, giving \eqref{eq:banzhafpath}. Reflection gives symmetry. Moving from $e_k$ to $e_{k+1}$ gains one path of each length $1,\ldots,n-k-1$ and loses one of each length $1,\ldots,k$. Both weights are positive, so the change has the sign of $n-1-2k$.
\end{proof}

For a link whose distance from both ends tends to infinity,
\eqref{eq:banzhafpath} gives a Banzhaf payoff approaching four from
below. Each of the $k(n-k)$ paths through $e_k$ has length at most
$n-1$, so \eqref{eq:shapleypath} gives
\[
 \psi_{e_k}^{\Sh}(G)\geq\frac{k(n-k)}{n-1}.
\]
Taking $k=\lfloor n/2\rfloor$ shows that the Shapley
edge value of a central link grows without bound
as $n\to\infty$.

\subsection{Equality of scores and agreement of rankings}

On a three-link path, unit demand between the endpoints alone
gives every link $1/3$ under Shapley and $1/4$ under Banzhaf.
All links tie under each rule. Which trees guarantee equality
of the payoffs themselves for every demand vector?

\begin{proposition}
\label{prop:universalequality}
Let $(N,E)$ be a tree with at least one link.
The equality
\[
 \psi_e^{\Sh}(G)=\psi_e^{\Ba}(G),
 \qquad e\in E,
\]
holds for every nonnegative demand vector if and
only if $(N,E)$ is a star.
\end{proposition}
\begin{proof}
If $(N,E)$ is a star, every pair of distinct nodes
is connected by a simple path of length at most two.
Hence, by Corollary~\ref{cor:convexvalues}, the two
edge values coincide for every nonnegative demand
vector.

Conversely, suppose that $(N,E)$ is not a star.
Then its diameter is at least three, and there
exists a simple path of length at least three.
Assigning unit demand between the endpoints of
this path and zero demand elsewhere yields, by
Corollary~\ref{cor:convexvalues}, a strictly greater
Shapley payoff than Banzhaf payoff for every link
belonging to the path.
Thus, equality cannot hold for every nonnegative
demand vector.
\end{proof}

\begin{figure}[!htbp]
\centering
\scalebox{0.9}{\begin{tikzpicture}[
 every node/.style={font=\scriptsize},
 station/.style={
  circle,draw,fill=white,inner sep=2.2pt
 },
 lone/.style={cyan!75!blue,very thick},
 ltwo/.style={red!80!black,very thick},
 lthree/.style={orange!85!black,very thick}
]

\begin{scope}

 \node[station,label=below:{Gran V\'ia}]
       (a) at (0,0) {};
 \node[station,label=below:{Sol}]
       (b) at (1.7,0) {};
 \node[station,label=below:{Sevilla}]
       (c) at (3.4,0) {};
 \node[station,label=above:{Callao}]
       (d) at (1.7,1.2) {};

 \draw[lone] (a)--(b);
 \draw[ltwo] (b)--(c);
 \draw[lthree] (b)--(d);

 \node at (1.7,-0.95)
       {(a) Star};
 \node at (1.7,-1.35)
       {Equal allocations};

\end{scope}

\begin{scope}[xshift=5.1cm]

 \node[station,label=below:{Noviciado}]
       (a) at (0,0) {};
 \node[station,label=below:{Santo Domingo}]
       (b) at (2.2,0) {};
 \node[station,label=below:{\'Opera}]
       (c) at (4.4,0) {};
 \node[station,label=below:{Sol}]
       (d) at (6.6,0) {};

 \draw[ltwo] (a)--(b)--(c)--(d);

 \node at (3.3,-0.95)
       {(b) Three-link path};
 \node at (3.3,-1.35)
       {Identical rankings};

\end{scope}

\begin{scope}[xshift=1.45cm,yshift=-2.8cm]

 \node[station,label=below:{San Bernardo}]
       (a) at (0,0) {};
 \node[station,label=below:{Noviciado}]
       (b) at (2.2,0) {};
 \node[station,label=below:{Santo Domingo}]
       (c) at (4.4,0) {};
 \node[station,label=below:{\'Opera}]
       (d) at (6.6,0) {};
 \node[station,label=below:{Sol}]
       (e) at (8.8,0) {};

 \draw[ltwo] (a)--(b)--(c)--(d)--(e);

 \node at (4.4,-0.95)
       {(c) Four-link path};
 \node at (4.4,-1.35)
       {Ranking reversals possible};

\end{scope}

\end{tikzpicture}}
\caption{Three subtrees of the Madrid Metro network.
The two values coincide for every demand vector in
(a), induce the same ranking for every demand vector
in (b), and may rank links differently in (c).}
\label{fig:metroranking}
\end{figure}
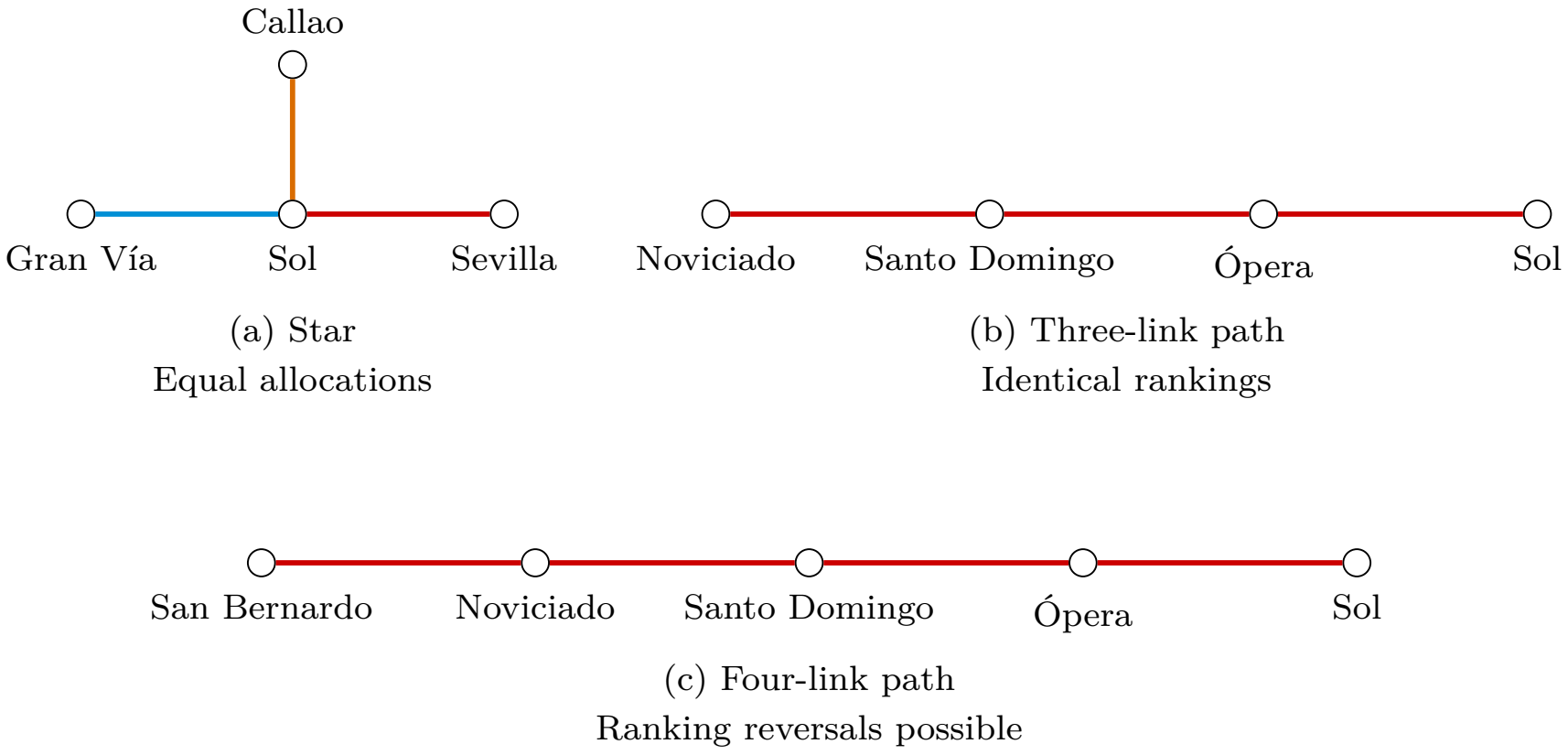

Table~\ref{tab:trees} distinguishes three questions. Does each
link receive at least as much under Shapley? Do the rules put
the links in the same order, including ties? Do they give every
link the same payoff? Each requirement must hold for every
nonnegative demand vector. Figure~\ref{fig:metroranking} gives
one Madrid example for each case.

\begin{table}[!htbp]
\centering
\small
\caption{Comparison of the Shapley and Banzhaf edge
values on trees for all nonnegative demand vectors.}
\label{tab:trees}
\begin{tabular}{ll}
\toprule
Property & Trees satisfying the property\\
\midrule
Componentwise Shapley dominance & All trees\\
Agreement in weak rankings & Stars and three-link paths\\
Equality of allocations & Stars\\
\bottomrule
\end{tabular}
\end{table}

Four links are enough for a strict reversal, and Corollary~\ref{cor:ranking} rules
one out on any smaller tree. The path in Figure~\ref{fig:metroranking}(c)
shows how the reversal arises when demand is concentrated on a three-link
path and a single link outside it.

\begin{example}
\label{ex:reversal}

Consider the four consecutive links of Line~2 of the
Madrid Metro connecting San Bernardo and Sol through
Noviciado, Santo Domingo, and \'Opera, as depicted in
Figure~\ref{fig:reversal}. Let $e_1,\ldots,e_4$ denote
these links in station order.

Suppose that there is unit demand between San Bernardo
and \'Opera and demand $x>0$ between \'Opera and Sol.
All other pairwise demands are zero. The associated
edge game is
\[
 r_G=u_{\{e_1,e_2,e_3\}}+xu_{\{e_4\}}.
\]

By linearity and Proposition~\ref{prop:unanimity},
the Shapley and Banzhaf edge allocations are given by
\[
 \psi^{\Sh}(G)=
 \left(\frac{1}{3},\frac{1}{3},\frac{1}{3},x\right),
 \qquad
 \psi^{\Ba}(G)=
 \left(\frac{1}{4},\frac{1}{4},\frac{1}{4},x\right).
\]

Consequently, a strict ranking reversal occurs if and
only if
\[
 \frac{1}{4}<x<\frac{1}{3}.
\]
For every $x$ in this interval, the Shapley edge value
ranks $e_1$, $e_2$ and $e_3$ above $e_4$, whereas the
Banzhaf edge value ranks $e_4$ above the other three
links.

At $x=1/4$, all four links are tied under the Banzhaf
value, while at $x=1/3$, they are tied under the
Shapley value. Hence, the two weak rankings differ
if and only if $x\in[1/4,1/3]$, with strict ranking
reversals occurring in the interior of this interval.

\begin{center}
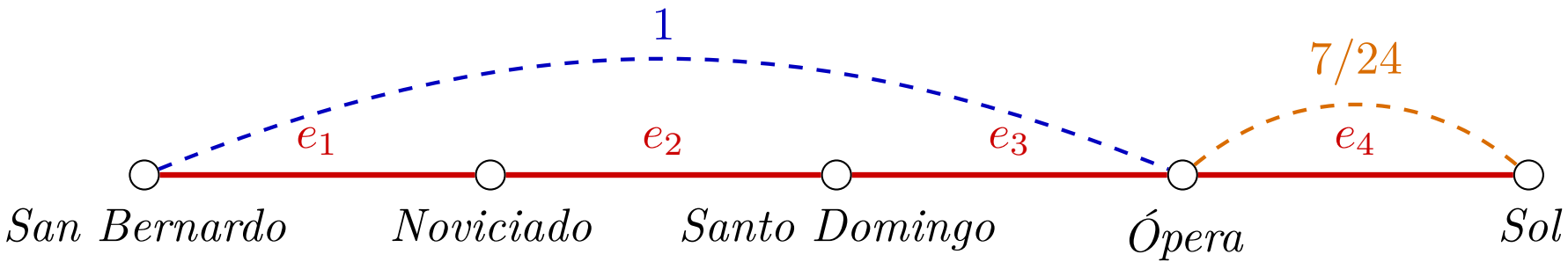

\begin{tikzpicture}[
 every node/.style={font=\small},
 station/.style={
  circle,draw,fill=white,inner sep=2.2pt
 },
 link/.style={red!80!black,very thick},
 demand/.style={dashed,thick}
]

\node[station,label=below:{San Bernardo}]
      (v1) at (0,0) {};
\node[station,label=below:{Noviciado}]
      (v2) at (2.6,0) {};
\node[station,label=below:{Santo Domingo}]
      (v3) at (5.2,0) {};
\node[station,label=below:{\'Opera}]
      (v4) at (7.8,0) {};
\node[station,label=below:{Sol}]
      (v5) at (10.4,0) {};

\foreach \i/\j in {1/2,2/3,3/4,4/5}{
 \draw[link] (v\i)--node[above]{$e_{\i}$}(v\j);
}

\draw[demand,blue!75!black]
 (v1) to[bend left=22]
 node[above]{$1$}(v4);

\draw[demand,orange!85!black]
 (v4) to[bend left=40]
 node[above]{$7/24$}(v5);

\end{tikzpicture}
\captionof{figure}{A strict ranking reversal on
Madrid Metro Line~2 for $x=7/24$. Dashed arcs indicate
the pairs of stations with positive connectivity demand
and their corresponding demand levels.}
\label{fig:reversal}
\end{center}

Figure~\ref{fig:reversal} illustrates the case
$x=7/24$, corresponding to the midpoint of the
ranking-reversal interval. Although both values
assign exactly the same payoff to $e_4$, this link
moves from the lowest-ranked position under the
Shapley value to the highest-ranked position under
the Banzhaf value.
\end{example}

The construction uses only a path of three links and a fourth link
outside it. Every tree with at least four links other than a star
contains such a configuration. Thus whenever universal ranking
agreement fails on a tree, demand on just two pairs suffices for a
strict reversal. By continuity, a sufficiently small positive demand
on each remaining pair preserves the reversal.

\section{Alternative routes and cyclic networks}
\label{sec:cyclic}

When two routes serve the same pair, a coalition containing both
earns the corresponding demand only once. To account for this overlap,
we first consider a single pair. For distinct $i,j\in N$, let
$\mathcal A_{ij}$ denote the family of simple paths
connecting them, identifying each path with its set
of links. The \emph{unit connectivity game} associated
with the pair $\{i,j\}$ is defined by
\[
 r_{ij}(L)=
 \begin{cases}
  1, & \text{if } i\leftrightarrow_L j,\\
  0, & \text{otherwise},
 \end{cases}
 \qquad L\subseteq E.
\]
The edge game can therefore be decomposed into a
demand-weighted sum of unit connectivity games:
\[
 r_G=\sum_{i<j}d_{ij}r_{ij}.
\]

A coalition $L\subseteq E$ connects nodes $i$ and $j$
if and only if it contains at least one path in
$\mathcal A_{ij}$. Since several of these paths may
be available simultaneously, the inclusion--exclusion
principle yields the following unanimity representation:
\begin{equation}
\label{eq:pathinclusion}
 r_{ij}=
 \sum_{\emptyset\ne\mathcal F\subseteq\mathcal A_{ij}}
 (-1)^{|\mathcal F|+1}
 u_{\bigcup_{P\in\mathcal F}P}.
\end{equation}
If no path connects $i$ and $j$, the sum is empty. If there is a
unique path $P$, the sum reduces to $u_P$. With two paths $P$ and
$Q$, the sum is $u_P+u_Q-u_{P\cup Q}$. A coalition containing both
paths would otherwise earn the same unit of demand twice.

\subsection{Allocation magnitudes on cycles}
\label{sec:cycles}

Consider a simple cycle $C_n$ with $n\geq 3$ nodes.
Every pair of distinct nodes $i$ and $j$ is connected
by exactly two simple paths, $P_{ij}$ and $Q_{ij}$,
whose link sets satisfy
\[
 P_{ij}\cap Q_{ij}=\emptyset,
 \qquad
 P_{ij}\cup Q_{ij}=E.
\]
Since either path is sufficient to connect the two
nodes, the inclusion--exclusion representation in
\eqref{eq:pathinclusion} reduces to
\[
 r_{ij}=u_{P_{ij}}+u_{Q_{ij}}-u_E.
\]
The negative term accounts for the simultaneous
availability of both paths, ensuring that the
corresponding demand is counted only once.

For each link $e\in E$, let $\ell_{ij}^e$ denote
the length of the unique path among $P_{ij}$ and
$Q_{ij}$ containing $e$.

Under unit demand, symmetry forces a tie among all links.
The size of the cycle determines which rule pays more per link.

\begin{proposition}
\label{prop:cycle}
Let $G=(N,v,E)$ be a weighted connectivity situation
in which $(N,E)=C_n$, with $n\geq 3$. For every
link $e\in E$,
\begin{align}
 \psi_e^{\Sh}(G)
 &=
 \sum_{i<j}d_{ij}
 \left(
 \frac{1}{\ell_{ij}^e}-\frac{1}{n}
 \right),
 \label{eq:shapleycycle}\\
 \psi_e^{\Ba}(G)
 &=
 \sum_{i<j}d_{ij}
 \left(
 \frac{1}{2^{\ell_{ij}^e-1}}
 -\frac{1}{2^{n-1}}
 \right).
 \label{eq:banzhafcycle}
\end{align}

If $d_{ij}=1$ for every $i<j$, all links receive
the same payoff under each value, and
\begin{align}
 \psi_e^{\Sh}(G)
 &=\frac{n-1}{2},
 \label{eq:shapleyunitcycle}\\
 \psi_e^{\Ba}(G)
 &=4-\frac{n^2+3n+4}{2^n}.
 \label{eq:banzhafunitcycle}
\end{align}
Consequently,
\[
 \begin{cases}
  \psi_e^{\Ba}(G)>\psi_e^{\Sh}(G),
  & \text{if } 3\leq n\leq 8,\\[4pt]
  \psi_e^{\Sh}(G)>\psi_e^{\Ba}(G),
  & \text{if } n\geq 9.
 \end{cases}
\]
\end{proposition}

\begin{proof}
Apply Proposition~\ref{prop:unanimity} to $u_{P_{ij}}+u_{Q_{ij}}-u_E$ and sum with weights $d_{ij}$. Under unit demand, symmetry and efficiency give $\binom n2/n$ for Shapley. Exactly $\ell$ paths of length $\ell$ contain a fixed link, one for each possible position in a fixed orientation. Thus Banzhaf gives $\sum_{\ell=1}^{n-1}\ell 2^{1-\ell}-\binom n2 2^{1-n}$. The sum equals $4-(n+1)2^{2-n}$ by the finite geometric series, yielding \eqref{eq:banzhafunitcycle}. Evaluating the formulas for $3\le n\le8$ shows that Banzhaf is larger, while for $n\ge9$ Shapley gives at least four and Banzhaf gives less than four.
\end{proof}

The Banzhaf payoff can also exceed the Shapley payoff on a bridge; Example~C.1 of the supplementary material shows this for a bridge attached to a triangle.

\begin{remark}\label{rem:levels}
The probabilistic Banzhaf value is not efficient: $\sum_{e}\psi^{\Sh}_e(G)=r_G(E)$, whereas
$\sum_{e}\psi^{\Ba}_e(G)=\sum_{\emptyset\neq L\subseteq E}|L|\,2^{1-|L|}\Delta_{r_G}(L)$.
Whenever the latter sum is positive, let
$\bar\psi^{\Ba}_e(G)=\psi^{\Ba}_e(G)\,r_G(E)\big/\sum_{f}\psi^{\Ba}_f(G)$.
This multiplies all payoffs by a common factor, so every ranking is unchanged.
On $C_n$ with unit demand, $\bar\psi^{\Ba}_e=r_G(E)/n=(n-1)/2=\psi^{\Sh}_e$:
the reversal in Proposition~\ref{prop:cycle} reflects only the total payout
($n\,\psi^{\Ba}_e$ versus $\binom n2$).
In Example~\ref{ex:parallel} below, the normalized Banzhaf payoffs are $(1/5,1/5,3/5)$,
so the bridge receives less than its Shapley payoff $2/3$.
Comparisons of $\psi^{\Ba}_e$ with $\psi^{\Sh}_e$ are therefore comparisons of levels;
statements about rankings are scale-free.
\end{remark}

\begin{example}
\label{ex:parallel}

Consider the triangle formed by Sol, Callao and Gran V\'ia,
with a branch from Sol to Sevilla. Put unit demand between
Gran V\'ia and Sevilla and zero demand elsewhere. Contracting
the link between Sol and Callao yields the
communication situation $G$ shown in
Figure~\ref{fig:parallel}. Since neither endpoint
of the positive-demand pair is involved in the
contraction, the demand remains unchanged.

Links $a$ and $b$ connect Gran V\'ia to the
contracted node $\{\text{Sol},\text{Callao}\}$,
while link $c$ connects this node to Sevilla.

\begin{center}
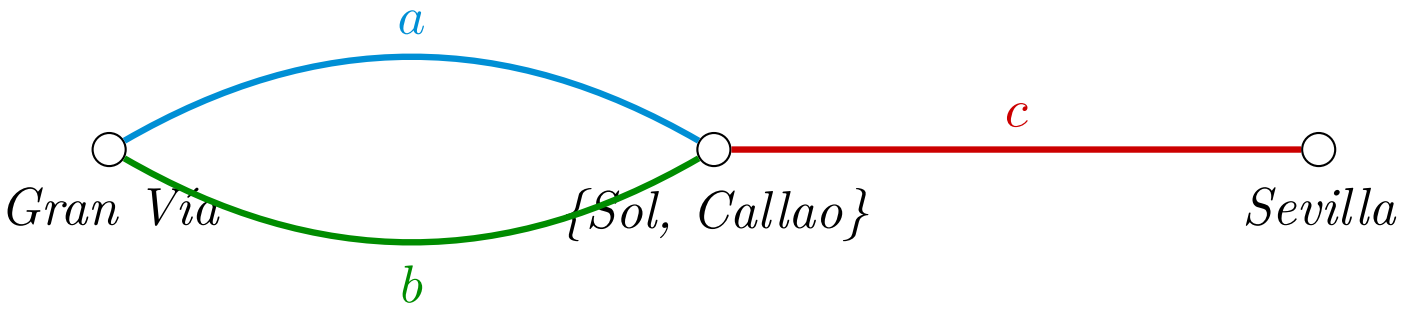

\begin{tikzpicture}[
 every node/.style={font=\small},
 station/.style={
  circle,draw,fill=white,inner sep=2.2pt
 }
]

\node[station,label=below:{Gran V\'ia}]
      (x) at (0,0) {};

\node[station,label=below:{\{Sol, Callao\}}]
      (y) at (4,0) {};

\node[station,label=below:{Sevilla}]
      (z) at (8,0) {};

\draw[cyan!75!blue,very thick]
      (x) to[bend left=30]
      node[above]{$a$}(y);

\draw[green!55!black,very thick]
      (x) to[bend right=30]
      node[below]{$b$}(y);

\draw[red!80!black,very thick]
      (y)--node[above]{$c$}(z);

\end{tikzpicture}
\captionof{figure}{Parallel links and a common
bridge after contracting the Sol--Callao link.}
\label{fig:parallel}
\end{center}

Connecting Gran V\'ia and Sevilla requires link $c$
and at least one of the two parallel links $a$ and $b$.
Hence, by inclusion--exclusion,
\[
 r_G=u_{\{a,c\}}+u_{\{b,c\}}-u_{\{a,b,c\}}.
\]
By Proposition~\ref{prop:unanimity} and linearity,
the resulting allocations, in the order $(a,b,c)$,
are
\[
 \psi^{\Sh}(G)=
 \left(\frac{1}{6},\frac{1}{6},\frac{2}{3}\right),
 \qquad
 \psi^{\Ba}(G)=
 \left(\frac{1}{4},\frac{1}{4},\frac{3}{4}\right).
\]
Thus, the Banzhaf edge value exceeds the Shapley
edge value for every link. In particular,
\[
 \psi_c^{\Ba}(G)=\frac{3}{4}>
 \frac{2}{3}=\psi_c^{\Sh}(G),
\]
even though $c$ is a bridge and belongs to both
simple paths connecting the pair of stations with
positive demand.
\end{example}

\section{Applications to metro networks}
\label{sec:apps}

We represent each station by a node and each direct rail segment
between consecutive stations by a link. Seville Metro Line~1 forms
a path. The central Madrid subnetwork contains both bridges and
cycles. To compare the two networks under the same demand assumption,
we first give each unordered station pair unit weight. A component
of $|C|$ stations then connects $\binom{|C|}{2}$ pairs, so
\[
 r_G(L)=\sum_{C\in N/L}\binom{|C|}{2}.
\]
The resulting scores measure the contribution of each segment
to connectivity under this demand scenario. They do not estimate
passenger flows or failure probabilities.

We compare both edge values with demand-weighted edge betweenness
\citep{freeman1977,brandes2001}. Let $\sigma_{ij}$ be the number of
paths between $i$ and $j$ with the fewest links, and let
$\sigma_{ij}(e)$ count those that contain $e$. We use the
unnormalized measure
\begin{equation}
 \Bet_e(d)=
 \sum_{\substack{i<j\\i\leftrightarrow_E j}}
 d_{ij}\frac{\sigma_{ij}(e)}{\sigma_{ij}}.
 \label{eq:metrobet}
\end{equation}
Betweenness divides each pair's demand equally among its shortest
paths and credits every link on a path with that path's share.
The two edge values also account for connections that become
relevant when other links are unavailable.

\subsection{Seville: common rankings and different allocations}
\label{sec:seville}

We model the 21 passenger stations shown on the operator's
Line~1 map, from Ciudad Expo to Olivar de Quintos
\citep{seville,junta2026}. The infrastructure description lists
22 stations \citep{junta}. We use the passenger map to determine
which stations can serve as origins and destinations.

Number the segments from Ciudad Expo, starting with $k=1$.
Under unit demand, segment $k$ lies on $k(21-k)$ paths.
All three measures rank San Bernardo--Nervi\'on and
Nervi\'on--Gran Plaza jointly first. Twelve segments lie within
$3\%$ of the maximum Banzhaf score but only four lie within
$3\%$ of the maximum Shapley score. The exponential weight
$2^{1-\ell}$ on a path of length $\ell$ gives long journeys little
influence under Banzhaf. Appendix~D of the supplementary material reports the scores and maps.

\subsection{Madrid: alternative routes and link rankings}
\label{sec:madrid}

\begin{figure}[!htb]
\centering
\includegraphics[width=.62\linewidth]{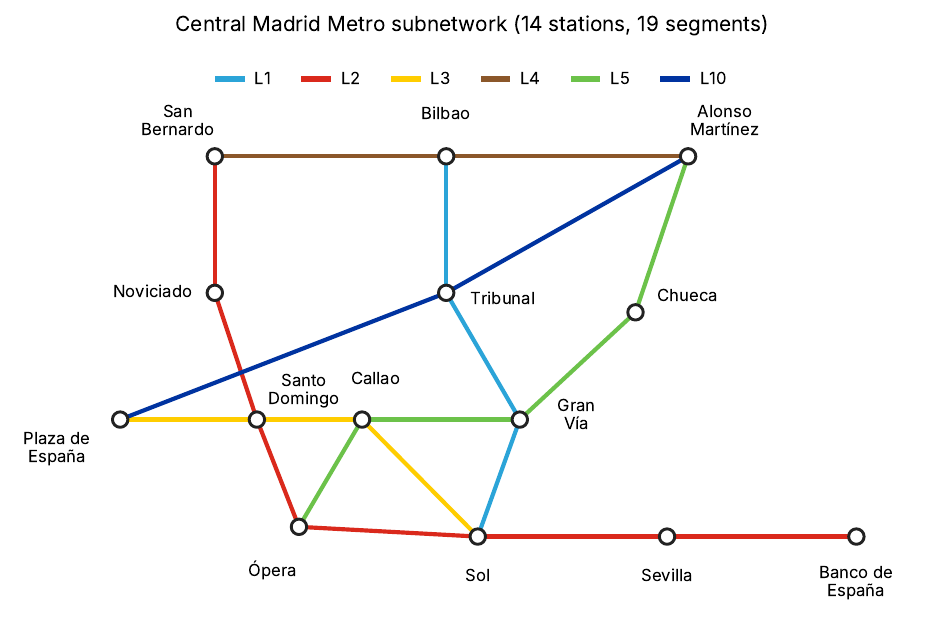}
\caption{Selected rail segments in central Madrid. Circles denote
stations. Only the links shown enter the calculations.}
\label{fig:central}
\end{figure}

The Madrid subnetwork in Figure~\ref{fig:central} contains
14 stations and 19 direct rail segments on Lines~1, 2, 3, 4, 5
and~10, selected from the official network map \citep{crtm2026}.
We represent each interchange by a single node. We keep
Plaza de Espa\~na and Noviciado separate and exclude the
pedestrian transfer between them. Lines that cross without
a station do not connect at the crossing.

We keep the 19 segments in Figure~\ref{fig:central} fixed in both
calculations. The second uses the Madrid trip counts. The subnetwork is small enough to evaluate every
coalition exactly and has $19-14+1=6$ independent cycles.
Only the two links on the branch from Sol to Banco de Espa\~na
are bridges. A route outside the subnetwork could bypass either
of them, so the rankings refer only to the selected segments.

Under unit demand, the full set of 19 links connects all $\binom{14}{2}=91$
station pairs. Alternative routes overlap, so the formulas for
paths and simple cycles do not apply directly. We compute
$r_G(L)$ once for each of the $2^{19}=524\,288$ coalitions and
reuse these values for all links. For each $e\in E$, we sum
its marginal contributions over coalitions of the same size,
\[
 M_e(k)=\sum_{\substack{L\subseteq E\setminus\{e\}\\ |L|=k}}
 \bigl[r_G(L\cup\{e\})-r_G(L)\bigr],
 \qquad k=0,\ldots,18.
\]
Shapley gives equal weight to each possible coalition size
and averages within each size. Banzhaf gives equal weight to
each individual coalition. Thus
\[
 \psi_e^{\Sh}(G)=\frac{1}{19}\sum_{k=0}^{18}
 \frac{M_e(k)}{\binom{18}{k}},
 \qquad
 \psi_e^{\Ba}(G)=\frac{1}{2^{18}}\sum_{k=0}^{18} M_e(k).
\]
This procedure is exact for the selected network. Its storage
and running time grow exponentially with the number of links,
which limits its use on larger networks
\citep{colbourn1987,aziz2009}.

For larger networks, both values can be estimated by sampling. For Shapley, draw a uniformly random ordering of $E$ and add the links one at a time, recording the demand joined by each link. For Banzhaf, include each link independently with probability $1/2$ and, for every link $e$, record $r_G(L\cup\{e\})-r_G(L\setminus\{e\})$ for the sampled set $L$. Each marginal contribution lies in $[0,D]$, where $D=\sum_{i<j}d_{ij}$, so after $T$ independent samples Hoeffding's inequality gives
\[
 \Pr\bigl(|\hat\psi_e-\psi_e|\ge\varepsilon\bigr)\le 2\exp\!\bigl(-2T\varepsilon^2/D^2\bigr).
\]
This bound is conservative. With the observed demand of Madrid, $D=19{,}676$ and $T=10{,}000$ the bound gives an absolute error below $268$ for any fixed link with probability at least $0.95$. Applying the union bound to all 19 links gives a simultaneous bound of $359$ for each allocation rule, whereas the mean maximum absolute error over the 19 links is $37$ for Shapley and $54$ for Banzhaf (Table~\ref{tab:sampling}). On Seville Line~1, where exact values follow from Proposition~\ref{prop:path}, the mean maximum absolute error is $4.0\%$ of the largest Shapley score and $2.2\%$ of the largest Banzhaf score. On a synthetic $6\times6$ grid with 60 links and unit demand, where exhaustive enumeration of all $2^{60}$ coalitions is computationally prohibitive, $2{,}000$ samples take $0.3$ seconds for Shapley and $11$ seconds for Banzhaf in unoptimized Python, and the median coefficient of variation across eight independent runs is $5.6\%$ and $3.3\%$, respectively. The sampled Shapley scores of the grid sum to $630=\binom{36}{2}$, as efficiency requires.

\begin{table}[!htbp]
\centering\small
\caption{Sampling estimates. Mean largest absolute error over all links and mean Kendall's $\tau$ between the estimated and the exact ranking. Madrid uses the observed demand, with 30 runs for $T=100$ and $1{,}000$ and 10 runs for $T=10{,}000$. Seville Line~1 uses unit demand and 5 runs, and its ranks are not compared because symmetric links tie.}
\label{tab:sampling}
\begin{tabular}{@{}llrrrr@{}}
\toprule
& & \multicolumn{2}{c}{Shapley} & \multicolumn{2}{c}{Banzhaf}\\
\cmidrule(lr){3-4}\cmidrule(l){5-6}
Network & $T$ & Error & $\tau$ & Error & $\tau$\\
\midrule
Madrid & 100 & 384.3 & 0.684 & 475.6 & 0.825\\
 & 1,000 & 121.2 & 0.855 & 132.5 & 0.944\\
 & 10,000 & 37.4 & 0.964 & 53.5 & 0.987\\
Seville & 10,000 & 0.57 & -- & 0.087 & --\\
\bottomrule
\end{tabular}
\end{table}

\begin{table}[!htbp]
\centering
\small
\setlength{\tabcolsep}{4pt}
\caption{Central Madrid under unit demand. Scores are rounded
to four decimal places. Ranks use unrounded scores, with 1
denoting the highest score. The two bridges are marked with
an asterisk.}
\label{tab:central}
\begin{tabular}{@{}lcrrrrrr@{}}
\toprule
& & \multicolumn{3}{c}{Score} & \multicolumn{3}{c}{Rank}\\
\cmidrule(lr){3-5}\cmidrule(l){6-8}
Segment & Line & Shapley & Banzhaf & Betw. & Sh. & Ba. & Betw.\\
\midrule
Bilbao--Tribunal & 1 & 4.1728 & 7.3783 & 15.0000 & 12 & 9 & 6\\
Tribunal--Gran V\'ia & 1 & 4.8028 & 9.2997 & 17.9000 & 6 & 1 & 4\\
Gran V\'ia--Sol & 1 & 4.3904 & 8.2087 & 20.0667 & 11 & 5 & 2\\
\addlinespace
Banco de Espa\~na--Sevilla$^{*}$ & 2 & 5.3343 & 4.0119 & 13.0000 & 4 & 19 & 9\\
Sevilla--Sol$^{*}$ & 2 & 10.7377 & 9.0358 & 24.0000 & 1 & 2 & 1\\
Sol--\'Opera & 2 & 3.9707 & 6.8542 & 14.0667 & 14 & 12 & 7\\
\'Opera--Santo Domingo & 2 & 6.5786 & 8.9212 & 18.0000 & 2 & 3 & 3\\
Santo Domingo--Noviciado & 2 & 4.8343 & 6.3908 & 13.5000 & 5 & 14 & 8\\
Noviciado--San Bernardo & 2 & 4.7682 & 6.2522 & 12.1667 & 7 & 15 & 10\\
\addlinespace
Sol--Callao & 3 & 3.1671 & 5.7507 & 6.0000 & 19 & 18 & 19\\
Callao--Plaza de Espa\~na & 3 & 4.4918 & 7.8485 & 10.0333 & 9 & 6 & 13\\
\addlinespace
San Bernardo--Bilbao & 4 & 6.3471 & 8.4361 & 15.5000 & 3 & 4 & 5\\
Bilbao--Alonso Mart\'inez & 4 & 3.5792 & 5.9938 & 7.0000 & 17 & 17 & 17\\
\addlinespace
Alonso Mart\'inez--Chueca & 5 & 3.8920 & 6.5136 & 7.5667 & 15 & 13 & 16\\
Chueca--Gran V\'ia & 5 & 4.5145 & 7.7324 & 10.9000 & 8 & 7 & 11\\
Gran V\'ia--Callao & 5 & 3.7045 & 7.0660 & 8.4000 & 16 & 10 & 14\\
Callao--\'Opera & 5 & 3.9926 & 7.0520 & 10.4333 & 13 & 11 & 12\\
\addlinespace
Alonso Mart\'inez--Tribunal & 10 & 3.3244 & 6.0237 & 6.1000 & 18 & 16 & 18\\
Tribunal--Plaza de Espa\~na & 10 & 4.3971 & 7.6556 & 8.3667 & 10 & 8 & 15\\
\bottomrule
\end{tabular}
\end{table}

The Shapley value ranks Sevilla--Sol first, well ahead of
\'Opera--Santo Domingo and San Bernardo--Bilbao
(Table~\ref{tab:central}). The Banzhaf value ranks
Tribunal--Gran V\'ia first, followed by Sevilla--Sol and
\'Opera--Santo Domingo. The largest change concerns the other
bridge, Banco de Espa\~na--Sevilla, which ranks fourth under
Shapley and last under Banzhaf. The Shapley scores sum to $91=r_G(E)$ and the unnormalized Banzhaf scores to $136.4255$, so levels are not comparable across rules and we compare ranks.

The two bridges are adjacent, yet removing one disconnects
many more station pairs than removing the other. Write $a$ for
Banco de Espa\~na--Sevilla and $b$ for Sevilla--Sol. Temporarily
set both aside and let $s(t)$ be the expected number of stations
in the component containing Sol when each of the other 17 links
is independently available with probability $t$. Under unit
demand, write $I_e(t)=\sum_{i<j}I_e^{ij}(t)$ for the expected
gain from adding $e$ when every other link, including the other
bridge, is independently available with probability $t$. Then
\[
 I_a(t)=1+t\,s(t),\qquad I_b(t)=(1+t)s(t).
\]

Indeed, adding $a$ always connects Banco de Espa\~na to Sevilla
and reaches the component of Sol only if $b$ is available.
Adding $b$ connects that component to Sevilla and, if $a$ is
available, to Banco de Espa\~na as well. The Shapley value
integrates each expression over $[0,1]$. The Banzhaf value
evaluates it at $t=1/2$, where the two
expressions give $4.0119$ and $9.0358$, respectively. At full
availability, $s(1)=12$, so removing the two bridges separately
disconnects 13 and 24 pairs, respectively.

Under unit demand, the two cooperative values disagree with
each other more often than either disagrees with betweenness
(Table~\ref{tab:metroagreement}). They reverse the order of
45 of the 171 pairs of links. Banco de Espa\~na--Sevilla alone
accounts for 15 of these reversals.

Appendix~D of the supplementary material compares the two maps and examines a change in demand.

\begin{table}[!htbp]
\centering
\small

\caption{Rank agreement for the 19 links in central Madrid.
Reversals count discordant pairs out of 171. Neither scenario has ties.}
\label{tab:metroagreement}
\setlength{\tabcolsep}{6pt}
\begin{tabular}{@{}llrrr@{}}
\toprule
Demand & Measures & Spearman's $\rho$ & Kendall's $\tau$ & Reversals\\
\midrule
Unit & Shapley and Banzhaf & 0.5526 & 0.4737 & 45\\
 & Shapley and betweenness & 0.7596 & 0.6491 & 30\\
 & Banzhaf and betweenness & 0.6842 & 0.5205 & 41\\
\midrule
Observed & Shapley and Banzhaf & 0.6965 & 0.5789 & 36\\
 & Shapley and betweenness & 0.7263 & 0.5322 & 40\\
 & Banzhaf and betweenness & 0.5000 & 0.3450 & 56\\
\bottomrule
\end{tabular}
\end{table}

\subsection{Link rankings under observed demand in Madrid}
\label{sec:madridod}

We used the origin--destination matrix provided by Metro de Madrid and updated in 2023. We matched
the station identifiers to the stop identifiers of the network and retained trips between distinct
stations in Figure~\ref{fig:central}. Summing the two directions
for each of the 91 pairs gives 19,676 trips on a winter working day. These counts identify
origins and destinations. Passengers may have used routes outside
the 19 links on which we evaluate connectivity.

\par\medskip
\noindent
\begin{minipage}{\linewidth}
\begin{minipage}[t]{.545\linewidth}
\vspace{0pt}
\centering
\includegraphics[width=\linewidth]{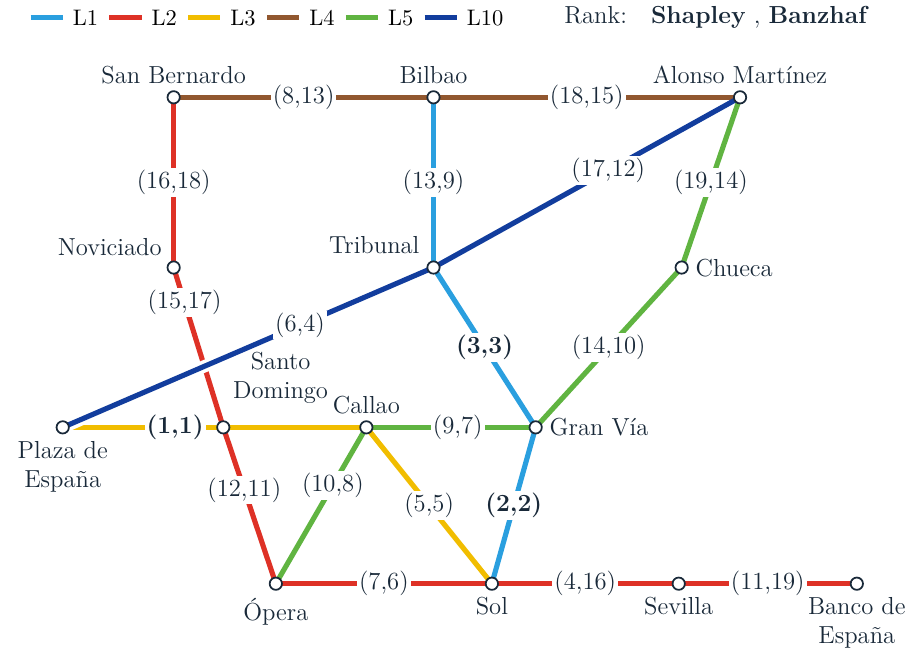}
\captionsetup{
 font=footnotesize,
 justification=raggedright,
 singlelinecheck=false
}
\captionof{figure}{Ranks (Shapley, Banzhaf) under observed demand.
Bold pairs mark the top three links.}
\label{fig:odnetwork}
\end{minipage}\hfill
\begin{minipage}[t]{.435\linewidth}
\vspace{0pt}
\centering
\captionsetup{
 font=footnotesize,
 justification=raggedright,
 singlelinecheck=false
}
\captionof{table}{Links in the top three under at least one
measure and demand scenario.}
\label{tab:madridOD}
\footnotesize
\setlength{\tabcolsep}{1.4pt}
\renewcommand{\arraystretch}{1.14}
\begin{tabular*}{\linewidth}
{@{\extracolsep{\fill}}lcccccc@{}}
\toprule
&\multicolumn{3}{c}{Unit}
&\multicolumn{3}{c}{Observed}\\
\cmidrule(r){2-4}\cmidrule(l){5-7}
Segment & Sh & B & Bt & Sh & B & Bt\\
\midrule
Callao--Plaza de Espa\~na
& 9 & 6 & 13 & \textbf{1} & \textbf{1} & 4\\
Gran V\'ia--Sol
& 11 & 5 & 2 & 2 & 2 & 2\\
Tribunal--Gran V\'ia
& 6 & \textbf{1} & 4 & 3 & 3 & \textbf{1}\\
Sevilla--Sol
& \textbf{1} & 2 & \textbf{1} & 4 & 16 & 7\\
Sol--\'Opera
& 14 & 12 & 7 & 7 & 6 & 3\\
San Bernardo--Bilbao
& 3 & 4 & 5 & 8 & 13 & 12\\
\'Opera--Santo Domingo
& 2 & 3 & 3 & 12 & 11 & 8\\
\bottomrule
\end{tabular*}

\par\smallskip
\raggedright\scriptsize
Sh = Shapley, B = Banzhaf, Bt = betweenness.
\end{minipage}
\end{minipage}
\par\medskip

Callao--Plaza de Espa\~na moves from ninth place under Shapley
and sixth under Banzhaf to first under both. The two values also
agree on the next two segments (Table~\ref{tab:madridOD}).
Their largest disagreement concerns Sevilla--Sol, fourth under
Shapley and sixteenth under Banzhaf (Figure~\ref{fig:odnetwork}).
Betweenness ranks Tribunal--Gran V\'ia first and Callao--Plaza de
Espa\~na fourth.

Across all 171 pairs of segments, Shapley and Banzhaf
disagree on 36 under observed demand, fewer than either does with
betweenness (40 and 56, respectively). Under unit demand, they
disagree with each other more often than either does with betweenness (Table~\ref{tab:metroagreement}).

Spearman's
$\rho$ depends on the squared rank differences, so a change of
several places has more influence than a change of one place.
With observed demand, Shapley is closer to Banzhaf by Kendall's
measure but closer to betweenness by Spearman's.

\textit{Sensitivity to demand between Sol and Plaza de Espa\~na.}
Of the 19,676 trips, 1,901 are between Sol and Plaza de Espa\~na.
Their unique shortest route runs through Callao. This pair accounts
for only $9.7\%$ of trips but contributes $36.5\%$ of the Shapley score
and $37.0\%$ of the Banzhaf score of Callao--Plaza de Espa\~na.
Set its demand to zero and keep the other 90 counts fixed. Callao--Plaza de Espa\~na drops from first to seventh
under Shapley and from first to fifth under Banzhaf.

We can locate the changes in first place without recalculating
the rankings for every trip count. Let $x$ denote the demand
between Sol and Plaza de Espa\~na. For each rule, let $a_e$ be the
score of link $e$ when $x=0$ and let $b_e$ be its score when this
pair alone has unit demand. By linearity, the score is $a_e+b_e x$.
Link $e$ therefore ranks first, possibly jointly, exactly when
\[
 (b_e-b_f)x\geq a_f-a_e\qquad\text{for all }f\ne e.
\]
Each comparison gives an upper bound, a lower bound or, if the
slopes coincide, a condition independent of $x$. Intersecting these
constraints with $[0,\infty)$ gives all demands for which $e$ ranks
first. Two evaluations of the score vector per rule suffice.

\begin{figure}[!htbp]
\centering
\includegraphics[width=.58\linewidth]{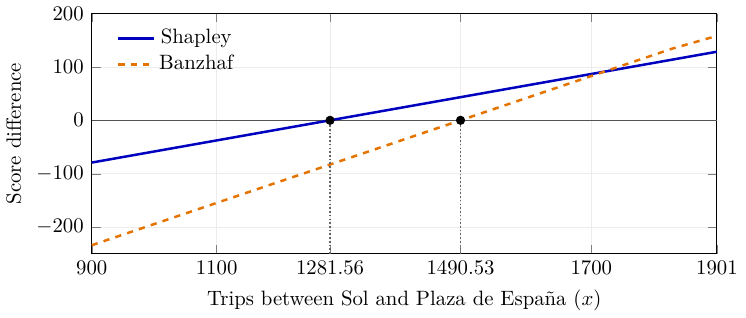}
\caption{Margin of Callao--Plaza de Espa\~na over its
highest-scoring rival, from 900 to 1,901 trips. A positive margin
indicates sole first place.}

\label{fig:madridOD}
\end{figure}

\begin{table}[!htbp]
\centering\small
\caption{Highest-ranked segment as trips between Sol
and Plaza de Espa\~na vary. Ranges include both integer endpoints.}
\label{tab:firstplace}
\begin{tabular}{@{}lll@{}}
\toprule
Trips & Shapley & Banzhaf\\
\midrule
0--567 & Sevilla--Sol & Tribunal--Gran V\'ia\\
568--1,281 & Gran V\'ia--Sol & Tribunal--Gran V\'ia\\
1,282--1,490 & Callao--Plaza de Espa\~na & Tribunal--Gran V\'ia\\
1,491 and above & Callao--Plaza de Espa\~na & Callao--Plaza de Espa\~na\\
\bottomrule
\end{tabular}
\end{table}

The first change under Shapley occurs at $x\simeq567.21$, when
Gran V\'ia--Sol catches up with Sevilla--Sol. To see when
Callao--Plaza de Espa\~na takes first place, compare its score
with that of its closest rival at the crossing. Under Shapley the
rival is Gran V\'ia--Sol, and under Banzhaf it is Tribunal--Gran V\'ia.
The two score differences, with coefficients rounded for display, are
\[
 \begin{aligned}
  \text{Shapley:}\quad &-265.808366+0.207411x,\\
  \text{Banzhaf:}\quad &-590.515396+0.396179x.
 \end{aligned}
\]
Using the unrounded coefficients, the differences vanish at
$x\simeq1{,}281.56$ and $x\simeq1{,}490.53$, respectively.
At each crossing both segments tie for first place. Checking
the other 17 competitors gives the intervals in
Table~\ref{tab:firstplace}.

For example, at 1,400 trips, Callao--Plaza de Espa\~na ranks
first under Shapley, whereas Tribunal--Gran V\'ia ranks first
under Banzhaf. Figure~\ref{fig:madridOD} shows the margin over
the strongest rival under each rule.

\textit{Sensitivity to the availability level.} Let $t$ be the common probability that each other segment is in service, and let $I_e(t)$ be the expected demand gained by adding $e$ (Remark~\ref{rem:avail}). At $t=1/2$, which gives the Banzhaf score, the top three segments are Callao--Plaza de Espa\~na ($2{,}830$), Gran V\'ia--Sol ($2{,}672$) and Tribunal--Gran V\'ia ($2{,}668$). For $t=0.9$, $0.95$ and $0.99$ the two bridges lead. Sevilla--Sol has importance $2{,}742$, $2{,}877$ and $2{,}972$, and Banco de Espa\~na--Sevilla $2{,}007$, $2{,}132$ and $2{,}225$. They are followed by San Bernardo--Bilbao ($999$, $515$ and $105$) and \'Opera--Santo Domingo ($824$, $415$ and $84$), which lie on two-link cuts. The Banzhaf ranking corresponds to an availability probability of one half, whereas the Shapley ranking averages marginal contributions over all availability levels. In the Madrid subnetwork, bridges and links belonging to two-link cuts occupy the highest positions when availability is close to one.

\FloatBarrier

\subsection{Which closures can be scheduled together?}
\label{sec:closures}

Under the observed demand, Callao--Plaza de Espa\~na ranks first
under both rules. Yet closing it alone leaves every station pair
connected. The two values average the contribution of a segment over
many configurations. For a planned closure, the operator may already
know which segments will be in service. For that set $L$, the loss of
connected demand from closing segment $e$ is
\[
 D_e(L)=r_G(L)-r_G(L\setminus\{e\}),\qquad e\in L.
\]
Suppose the operator can undertake one of two jobs of equal cost
and duration. Which closure would leave fewer trips without a route,
Callao--Plaza de Espa\~na or Sevilla--Sol?

\begin{figure}[!htbp]
\centering
\definecolor{railink}{HTML}{183B59}
\definecolor{railred}{HTML}{BB3029}
\definecolor{railgreen}{HTML}{007458}
\definecolor{railgrey}{HTML}{8998A5}
\begin{tikzpicture}[x=1cm,y=1cm,font=\sffamily\scriptsize,
 base/.style={draw=railgrey,line width=.82pt},
 option/.style={draw=railink,line width=1.8pt},
 alternate/.style={draw=railgreen,line width=2.2pt},
 closed/.style={draw=railred,line width=1.55pt,dash pattern=on 3pt off 1.6pt},
 station/.style={circle,draw=railink,line width=.6pt,fill=white,inner sep=0pt,minimum size=4pt},
 markclosed/.style={fill=white,inner sep=0pt,text=railred,font=\sffamily\bfseries\small},
 lab/.style={inner sep=.8pt,text=railink,align=center}]
\foreach \k/\dx/\heading/\loss in {1/0/{(a) All segments open}/{All 19 segments in service},2/5.33/{(b) One closure}/{0 trips disconnected},3/10.66/{(c) Two closures}/{{4,469 trips disconnected}}}{
\begin{scope}[xshift=\dx cm]
\node[font=\sffamily\bfseries\footnotesize,text=railink] at (2.43,3.98) {\heading};
\coordinate (SB) at (.83,3.47);
\coordinate (B) at (2.20,3.47);
\coordinate (A) at (4.39,3.47);
\coordinate (N) at (-.08,2.52);
\coordinate (T) at (2.20,2.52);
\coordinate (H) at (4.04,2.43);
\coordinate (P) at (1.45,2.04);
\coordinate (D) at (-.08,1.14);
\coordinate (C) at (2.20,1.43);
\coordinate (G) at (3.40,1.43);
\coordinate (O) at (1.57,.49);
\coordinate (S) at (3.00,.49);
\coordinate (V) at (3.97,.49);
\coordinate (E) at (4.79,.49);
\draw[base] (S)--(G)--(H)--(A)--(B)--(SB)--(N)--(D)--(O)--(S)--(C)--(O);
\draw[base] (B)--(T)--(A) (V)--(E);
\draw[option] (S)--(V);
\draw[white,line width=4pt] (P)--(T);
\ifnum\k=1
 \draw[base] (P)--(T)--(G)--(C);
 \draw[option] (P)--(C);
\else
 \draw[closed] (P)--(C);
 \node[markclosed] at (1.825,1.735) {$\boldsymbol{\times}$};
 \ifnum\k=2
  \draw[alternate] (P)--(T)--(G)--(C);
 \else
  \draw[base] (T)--(G)--(C);
  \draw[closed] (P)--(T);
  \node[markclosed] at (1.84,2.29) {$\boldsymbol{\times}$};
  \fill[railred!13] (P) circle (7pt);
  \draw[railred,thick] (P) circle (5pt);
 \fi
\fi
\foreach \v in {SB,B,A,N,T,H,P,C,G,O,S,V,E}{\node[station] at (\v) {};}

\node[station] at (D) {};
\node[lab,above left] at (2.09,2.65) {Tribunal};
\node[lab] at (.65,1.97) {Plaza de\\Espa\~na};
\node[lab] at (1.59,1.30) {Callao};
\node[lab,right] at (3.53,1.42) {Gran V\'ia};
\node[lab,below] at (3,.37) {Sol};
\node[lab,below] at (4.04,.37) {Sevilla};
\ifnum\k=1
\node[text=railink,font=\sffamily\bfseries\footnotesize] at (2.43,-.44) {\loss};
\else
\ifnum\k=2
\node[text=railgreen,font=\sffamily\bfseries\footnotesize] at (2.43,-.44) {\loss};
\else
\node[text=railred,font=\sffamily\bfseries\footnotesize] at (2.43,-.44) {\loss};
\fi\fi
\end{scope}}
\foreach \dx in {5.095,10.425}{\draw[railgrey!45] (\dx,4.16)--(\dx,-.66);}
\draw[option] (1.8,-1.03)--(2.42,-1.03) node[right,lab] {Maintenance options};
\draw[alternate] (6.6,-1.03)--(7.22,-1.03) node[right,lab] {Alternative route};
\draw[closed] (10.91,-1.03)--(11.62,-1.03) node[right,lab] {Closed segment};
\node[markclosed] at (11.265,-1.03) {$\boldsymbol{\times}$};
\end{tikzpicture}
\caption{Access to Plaza de Espa\~na in the Madrid subnetwork. When the
link to Callao closes, passengers can still reach Callao via Tribunal
and Gran V\'ia (b). Closing the link to Tribunal as well isolates
Plaza de Espa\~na (c). The panels show the 14 stations in Figure~\ref{fig:central}.}
\label{fig:closurepaths}
\end{figure}
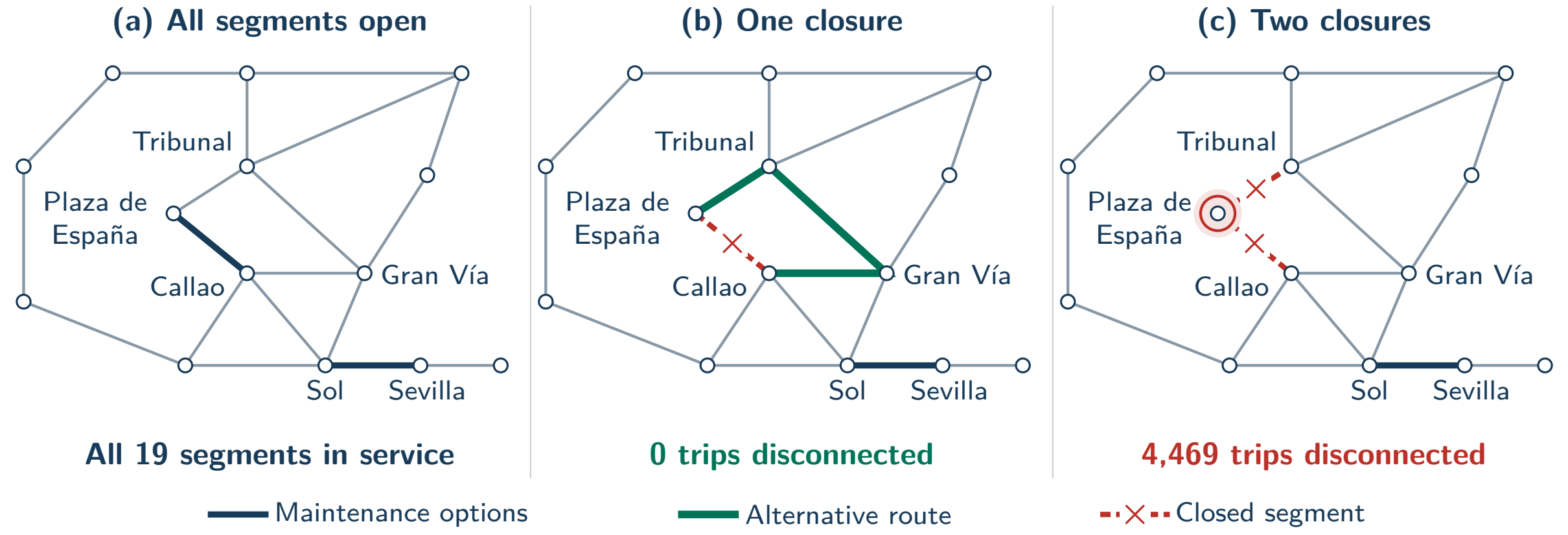

\begin{table}[!htbp]
\centering\small
\caption{Additional trips disconnected by each maintenance option.
Bold type identifies the smaller loss in each row.}
\label{tab:closures}
\begin{tabular}{@{}lrr@{}}
\toprule
& \multicolumn{2}{c}{Segment proposed for closure}\\
\cmidrule(l){2-3}
Segment already closed & Callao--Plaza de Espa\~na & Sevilla--Sol\\
\midrule
None & \textbf{0} & 2,994\\
Tribunal--Plaza de Espa\~na & 4,469 & \textbf{2,994}\\
\bottomrule
\end{tabular}
\end{table}

If all segments are open, the operator can close Callao--Plaza de
Espa\~na and retain access via Tribunal (Figure~\ref{fig:closurepaths}b).
Closing Sevilla--Sol would instead cut off Sevilla and Banco de
Espa\~na from the rest of the subnetwork, affecting 2,994 trips.
If Tribunal--Plaza de Espa\~na is already closed, the choice reverses.
Closing Sevilla--Sol now preserves a route for \textbf{1,475 more trips}
than closing Callao--Plaza de Espa\~na (Table~\ref{tab:closures}).

This reversal can be explained by
Theorem~\ref{thm:interaction}. Let $e$ and $f$
denote the links connecting Plaza de Espa\~na
to Callao and Tribunal, respectively, and let
$L=E\setminus\{e,f\}$. Contracting $L$ leaves
two parallel links between Plaza de Espa\~na
and the component containing the remaining
stations. The aggregate demand between these
components comprises all 4,469 trips to or from
Plaza de Espa\~na within the subnetwork.
Consequently,
\[
 D_{ef}r_G(L)=-4{,}469.
\]
The two links are substitutes. The magnitude of their interaction gives the excess loss from closing both. Figure~\ref{fig:pairs} and Table~\ref{tab:pairs} rank the five strongest substitution effects under observed demand. The largest occurs when closing \'Opera--Santo Domingo and San Bernardo--Bilbao isolates Santo Domingo, Noviciado and San Bernardo, disconnecting 4,497 trips.

\par\medskip\noindent\begin{minipage}{\linewidth}
\centering
\begin{minipage}[t]{.50\linewidth}
\vspace{0pt}\centering\footnotesize
\setlength{\tabcolsep}{3pt}
\captionsetup{font=footnotesize,justification=raggedright,singlelinecheck=false}
\captionof{table}{Five pairs of links with the strongest substitution effects under observed demand, ranked by $-D_{ef}r_G(E\setminus\{e,f\})$.}
\label{tab:pairs}
\begin{tabular}{@{}lr@{}}
\toprule
Pair of segments & Excess loss (trips)\\
\midrule
\shortstack[l]{\'Opera--Santo Domingo\\ San Bernardo--Bilbao} & 4,497\\[3pt]
\shortstack[l]{Callao--Plaza de Espa\~na\\ Tribunal--Plaza de Espa\~na} & 4,469\\[3pt]
\shortstack[l]{Santo Domingo--Noviciado\\ San Bernardo--Bilbao} & 3,842\\[3pt]
\shortstack[l]{\'Opera--Santo Domingo\\ Noviciado--San Bernardo} & 2,823\\[3pt]
\shortstack[l]{Noviciado--San Bernardo\\ San Bernardo--Bilbao} & 2,242\\
\bottomrule
\end{tabular}
\end{minipage}\hfill
\begin{minipage}[t]{.47\linewidth}
\vspace{0pt}\centering
\definecolor{pairred}{HTML}{BB3029}\definecolor{pairor}{HTML}{D98200}
\scalebox{1.0}{\begin{tikzpicture}[x=1cm,y=1cm,font=\sffamily\scriptsize,
 base/.style={draw=gray!60,line width=.8pt},
 chain/.style={draw=pairred,line width=2pt},
 plaza/.style={draw=pairor,line width=2pt},
 st/.style={circle,draw=black!70,fill=white,inner sep=0pt,minimum size=3pt}]
\coordinate (SB) at (.83,3.47);\coordinate (B) at (2.20,3.47);\coordinate (A) at (4.39,3.47);
\coordinate (N) at (-.08,2.52);\coordinate (T) at (2.20,2.52);\coordinate (H) at (4.04,2.43);
\coordinate (P) at (1.45,2.04);\coordinate (D) at (-.08,1.14);\coordinate (C) at (2.20,1.43);
\coordinate (G) at (3.40,1.43);\coordinate (O) at (1.57,.49);\coordinate (S) at (3.00,.49);
\coordinate (V) at (3.97,.49);\coordinate (E) at (4.79,.49);
\draw[base] (S)--(G)--(H)--(A)--(B) (S)--(C)--(O) (S)--(O) (B)--(T)--(A) (T)--(G)--(C) (V)--(E) (S)--(V);
\draw[chain] (O)--(D)--(N)--(SB)--(B);
\draw[plaza] (P)--(C) (P)--(T);
\foreach \v in {SB,B,A,N,T,H,P,D,C,G,O,S,V,E}{\node[st] at (\v) {};}
\node[above] at (SB) {San Bernardo};\node[above] at (B) {Bilbao};
\node[left] at (N) {Noviciado};\node[left] at (D) {Santo Domingo};
\node[below] at (O) {\'Opera};\node[left,align=right] at (P) {Plaza de\\Espa\~na};
\node[above right] at (T) {Tribunal};\node[below] at (C) {Callao};
\end{tikzpicture}}
\captionsetup{font=footnotesize,justification=raggedright,singlelinecheck=false}

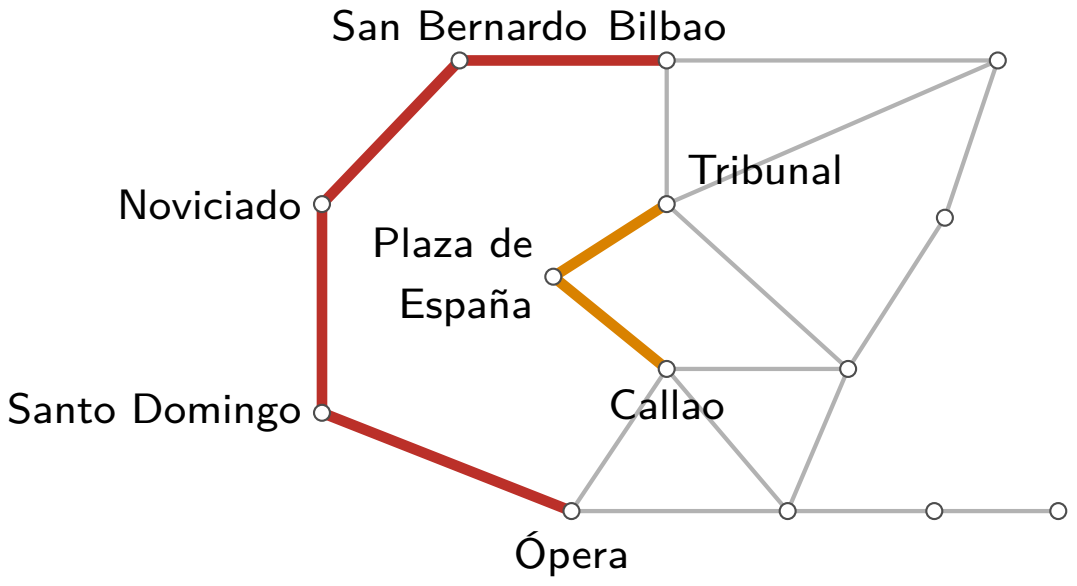
\captionof{figure}{Segments in the pairs of Table~\ref{tab:pairs}: the chain from \'Opera to Bilbao (red) and the two access links to Plaza de Espa\~na (orange).}
\label{fig:pairs}
\end{minipage}
\end{minipage}\par\medskip

Individual link rankings alone can mislead planners when another closure is scheduled. Any detour counts as a connection. Passengers may also have routes outside the subnetwork, including the pedestrian transfer to Noviciado.

\section{Conclusions}
\label{sec:conclusions}

Link deletion and contraction connect the axiomatic analysis of the two values with the study of link interactions. For a fixed network, convexity depends only on which pairs have positive demand. The bridge criterion yields a linear-time convexity test and a polynomial-time algorithm for both values in convex connectivity games.

Rankings can also depend on demand magnitudes. On trees, Shapley weakly dominates Banzhaf, but only stars and three-link paths guarantee rank agreement for every nonnegative demand vector. In networks with cycles, a bridge can receive more under Banzhaf than under Shapley. Normalization preserves rankings within a game but may reverse the comparison for an individual link (Remark~\ref{rem:levels}).

In Madrid, consider the 1,901 trips between Sol and Plaza de Espa\~na, holding the other 90 counts fixed. A reduction of 411 trips puts Tribunal--Gran V\'ia first under Banzhaf. Under Shapley, Callao--Plaza de Espa\~na retains first place until the reduction reaches 620 trips, when Gran V\'ia--Sol takes the lead.

Shapley allocates all connected demand. Banzhaf measures the expected gain from restoring a link when each other link is independently available with probability $1/2$. For infrequent failures, $I_e(t)$ at higher availability levels or the weighting in Remark~\ref{rem:avail} may be more informative. Both Madrid bridges lead at all three high availability levels in Section~\ref{sec:madridod}.

The effect of a closure depends on which other links remain open. Closing both access links to Plaza de Espa\~na disconnects 4,469 trips within the subnetwork. Future research could examine how travel times, capacity constraints and temporal variation in demand affect rankings and joint closures.

\par\medskip\noindent\textbf{Acknowledgments.}
Both authors acknowledge support from grant PID2022-137211NB-I00 (MICIU/AEI/10.13039/501100011033 and ERDF, EU). E. Algaba also acknowledges IMUS Mar\'ia de Maeztu grant CEX2024-001517-M (MICIU/AEI/10.13039/501100011033).

\end{document}


\maketitle
\appendix
\renewcommand{\thefigure}{S\arabic{figure}}
\renewcommand{\thetable}{S\arabic{table}}
\renewcommand{\theequation}{S\arabic{equation}}
Numbers without a letter prefix refer to the main article.
Throughout, $G=(N,v,E)$ denotes a communication situation and
$r_G$ its edge game. In the demand model, $d_{ij}$ denotes
the weight of the unordered pair $\{i,j\}$.
\section{Edge values, reliability and allocation axioms}

Applying the Shapley and probabilistic Banzhaf values to the
edge game $(E,r_G)$ gives rise to two link allocation rules,
which we refer to as the \emph{Shapley edge value} and the
\emph{Banzhaf edge value}, respectively:
\[
 \psi_e^{\Sh}(G)=\Sh_e(E,r_G),\qquad
 \psi_e^{\Ba}(G)=\Ba_e(E,r_G),\qquad e\in E.
\]

By linearity and Proposition~2.1, the formulas in terms of Harsanyi dividends \citep{Harsanyi1959} are
\[
 \psi_e^{\Sh}(G)=
 \sum_{\substack{L\subseteq E\\ e\in L}}
 \frac{\Delta_{r_G}(L)}{|L|},
 \qquad
 \psi_e^{\Ba}(G)=
 \sum_{\substack{L\subseteq E\\ e\in L}}
 2^{1-|L|}\Delta_{r_G}(L).
\]
The two weights agree for $|L|=1,2$. For $|L|\geq 3$,
$2^{1-|L|}<1/|L|$. A positive dividend of such a coalition therefore
contributes more to each member's Shapley payoff. A negative dividend
reduces that payoff by more. This sign distinction will matter when
several routes connect the same pair of nodes.

The identity of the players matters when interpreting these weights.
On a subclass of union-stable systems, \citet{algaba2015power}
recover the position value by distributing dividends among the
members of a coalition in proportion to their influence.
Here $L$ is a coalition of links. Under Shapley its members share
the full dividend equally. Under the probabilistic Banzhaf value
they receive a total of $|L|2^{1-|L|}\Delta_{r_G}(L)$.

\subsection{Link availability and network reliability}

Let $p_f$ be the probability that link $f$ is available and assume
that links are available independently. Write $\mathbf p=(p_f)_{f\in E}$.
The expected worth of the available links is the multilinear
extension of the edge game \citep{owen1972,owen1975},
\[
 R_{r_G}(\mathbf p)=
 \sum_{L\subseteq E}r_G(L)
 \prod_{f\in L}p_f
 \prod_{f\in E\setminus L}(1-p_f).
\]
Grouping the terms according to whether link $e$ is available
and differentiating with respect to $p_e$ yields
\[
 \frac{\partial R_{r_G}(\mathbf p)}{\partial p_e}
 =
 \sum_{L\subseteq E\setminus\{e\}}
 \bigl[r_G(L\cup\{e\})-r_G(L)\bigr]
 \prod_{f\in L}p_f
 \prod_{f\in E\setminus(L\cup\{e\})}(1-p_f).
\]
The right-hand side is independent of $p_e$. Holding the other
probabilities fixed, the derivative therefore equals the difference
in expected worth between making $e$ available with certainty and
removing it. In the connectivity model, this difference is the
expected demand that restoring $e$ would reconnect.

To recover the Shapley and Banzhaf edge values, let $m=|E|$
and consider the case in which all links have a common
availability probability, that is, $\mathbf p=t\mathbf 1$
for $t\in[0,1]$. Each configuration
$L\subseteq E\setminus\{e\}$ of the remaining links then
occurs with probability $t^{|L|}(1-t)^{m-1-|L|}$.
Setting $t=1/2$ assigns the same probability $2^{1-m}$
to every configuration, thereby recovering the Banzhaf
weights. In contrast, integrating over $t$ yields the
Shapley weights, since
\[
 \int_0^1 t^{|L|}(1-t)^{m-1-|L|}\,dt
 =\frac{|L|!(m-1-|L|)!}{m!}.
\]
Consequently, the two edge values admit the representations
\begin{align}
 \psi_e^{\Sh}(G)&=\int_0^1
 \left.\frac{\partial R_{r_G}(\mathbf p)}{\partial p_e}
 \right|_{\mathbf p=t\mathbf 1}\,dt,\\
 \psi_e^{\Ba}(G)&=
 \left.\frac{\partial R_{r_G}(\mathbf p)}{\partial p_e}
 \right|_{\mathbf p=\frac12\mathbf 1}.
\end{align}

In the weighted connectivity model, the expected worth can be
computed one pair at a time. Let $L$ be the random set of available
links. A pair $i,j$ contributes $d_{ij}$ whenever $L$ connects its
endpoints. By linearity of expectation,

\[
 R_d(\mathbf p)=\sum_{i<j}d_{ij}\,
 \mathbb P_{\mathbf p}(i\leftrightarrow_L j),
 \qquad R_d=R_{r_G}.
\]

Birnbaum's importance measure \citep{birnbaum1969} gives the rate
at which the probability of connecting $i$ and $j$ changes with the
availability of link $e$. When all links have availability $t$, this
rate is

\[
 I_e^{ij}(t)=
 \left.\frac{\partial
 \mathbb P_{\mathbf p}(i\leftrightarrow_L j)}
 {\partial p_e}\right|_{\mathbf p=t\mathbf 1}.
\]
Equivalently, $I_e^{ij}(t)$ is the probability that link $e$
is pivotal for the connection between $i$ and $j$, meaning
that these nodes are disconnected in its absence but become
connected upon its addition. Combining the preceding representations with the
demand-weighted decomposition of $R_d$ gives
\begin{align}
 \psi_e^{\Sh}(G)&=\sum_{i<j}d_{ij}\int_0^1 I_e^{ij}(t)\,dt,\\
 \psi_e^{\Ba}(G)&=\sum_{i<j}d_{ij}I_e^{ij}(1/2).
\end{align}
For each pair, Shapley averages the link's importance over $t\in[0,1]$,
whereas Banzhaf takes its value at $t=1/2$. Both rules weight the
result by the demand for that pair.

There is also a lifetime interpretation. If link lifetimes are
independent, identically distributed and continuous, the
Barlow--Proschan index \citep{BarlowProschan1975} equals the Shapley
value of the system's structure function \citep{MarichalMathonet2013}.
Applying this identity to each connected pair gives the Shapley edge
value as a demand-weighted sum of two-terminal importance indices.

\subsection{Characterizations on TU games}
\label{sec:tuaxioms}

An allocation rule $\Phi$ assigns to each
game $(N,v)$ with $N\ne\emptyset$ a vector
$\Phi(N,v)\in\mathbb R^N$, where $\Phi_i(N,v)$ denotes
the payoff assigned to player $i$.

For $j\in N$, we distinguish two games on $N\setminus\{j\}$.
If $j$ is absent, the game is $v|_{N\setminus\{j\}}$.
If $j$ is already present, the remaining players face the game
\[
 v^j(S)=v(S\cup\{j\})-v(\{j\}),
 \qquad S\subseteq N\setminus\{j\}.
\]
Thus, $v^j(S)$ represents the marginal contribution of
coalition $S$ to the singleton coalition $\{j\}$.

The first two axioms concern the total
payoff and the effect players have on one another.

\medskip\noindent
\textbf{Efficiency (EFF).}
The players share the entire worth of the grand coalition.
For every $(N,v)$,
\[
 \sum_{i\in N}\Phi_i(N,v)=v(N).
\]

\medskip\noindent
\textbf{Balanced contributions (BC).}
Removing $j$ affects the payoff of $i$ by the same amount as
removing $i$ affects the payoff of $j$. For distinct $i,j\in N$,
\begin{align*}
 &\Phi_i(N,v)-\Phi_i(N\setminus\{j\},v|_{N\setminus\{j\}})=\Phi_j(N,v)-\Phi_j(N\setminus\{i\},v|_{N\setminus\{i\}}).
\end{align*}

\citet{myerson} showed that EFF and BC uniquely characterize
the Shapley value. The Banzhaf value also satisfies BC. Indeed,
in the dividend representation both differences equal
$\sum_{\{i,j\}\subseteq T\subseteq N}2^{1-|T|}\Delta_v(T)$.
It can violate EFF, as in the unanimity game $u_N$ with $|N|=3$,
where the three payoffs sum to $3/4$.

The next two axioms fix the payoff in a one-player game and relate
each player's payoff to the payoffs in the restriction and the
conditional game defined at the start of this subsection.

\medskip\noindent
\textbf{Singleton calibration (SC).}
A sole player receives the full worth of the game.
For every one-player game $(\{i\},v)$,
\[
 \Phi_i(\{i\},v)=v(\{i\}).
\]

\medskip\noindent
\textbf{Equiprobable reduction (ER).}
A player's payoff is the average of the payoffs obtained when
another player is absent and when that player is already present.
For distinct $i,j\in N$,
\[
 \Phi_i(N,v)=
 \tfrac12\Phi_i(N\setminus\{j\},v|_{N\setminus\{j\}})
 +\tfrac12\Phi_i(N\setminus\{j\},v^j).
\]

\noindent
To verify ER for the Banzhaf value, fix $i$ and condition on
whether $j$ belongs to the coalition that $i$ joins. In either
case every player in $N\setminus\{i,j\}$ is included independently
with probability $1/2$. When $j$ is absent, $i$ contributes to
$v|_{N\setminus\{j\}}$. When $j$ is present, $i$ contributes to
$v^j$. The two cases are equally likely, which gives ER. Conversely,
SC fixes the payoff for one player, and ER then determines every
payoff by induction on $|N|$.

The amalgamation axioms of \citet{lehrer} and \citet{nowak} merge
two players into one. A closer comparison is the value-free reduction
of \citet{PerezCastrilloSun2021}. When one player leaves, their
reduced game is the mean of the restriction and the conditional game.
ER takes the mean of the two payoffs. Linearity makes these operations
equivalent for the Banzhaf value, although the induction above does
not assume linearity. Keeping the games separate gives each a direct
network interpretation.

\FloatBarrier
\section{Null links}
\subsection{A null branch}

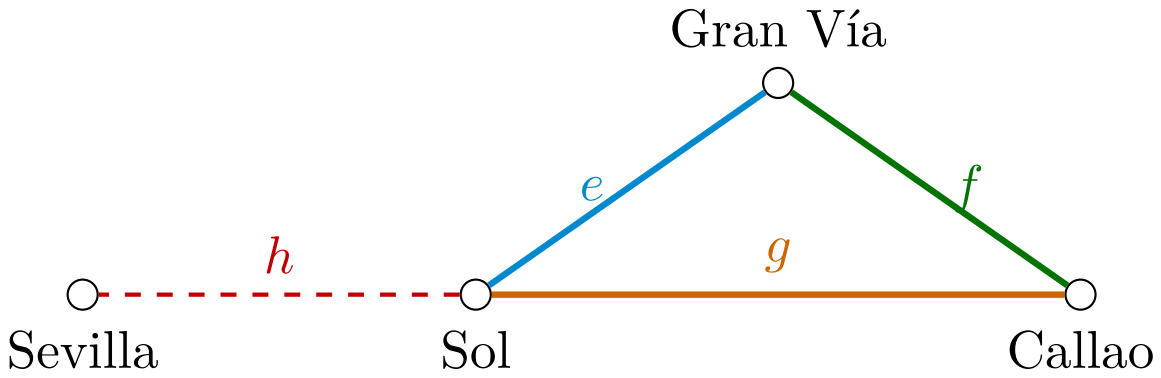
\begin{figure}[!htbp]\centering
\begin{tikzpicture}[every node/.style={font=\small},
 station/.style={circle,draw,fill=white,inner sep=2pt}]
\node[station,label=below:Sevilla](z) at (-2.6,0){};
\node[station,label=below:Sol](s) at (0,0){};
\node[station,label=above:Gran V\'ia](a) at (2,1.4){};
\node[station,label=below:Callao](t) at (4,0){};
\draw[cyan!70!blue,very thick](s)--node[left]{$e$}(a);
\draw[green!45!black,very thick](a)--node[right]{$f$}(t);
\draw[orange!80!black,very thick](s)--node[above]{$g$}(t);
\draw[red!75!black,dashed,thick](s)--node[above]{$h$}(z);
\end{tikzpicture}
\caption{With demand only between Sol and Callao, the dashed link
to Sevilla is null.}\label{fig:nullbranch}
\end{figure}

\begin{example}\label{ex:nullbranch}
In the Madrid Metro subnetwork in Figure~\ref{fig:nullbranch},
suppose that demand is one between Sol and Callao and zero
elsewhere. Let $h$ denote the Sol--Sevilla link. Sol and Callao are connected either directly
by $g$ or through Gran V\'ia by $e$ and $f$. By inclusion--exclusion,
\[
 r_G=u_{\{g\}}+u_{\{e,f\}}-u_{\{e,f,g\}}.
\]
By Proposition~2.1, in the order $(e,f,g,h)$,
\[
 \psi^{\Sh}(G)=(1/6,1/6,2/3,0),\qquad
 \psi^{\Ba}(G)=(1/4,1/4,3/4,0).
\]
The bridge $h$ lies on neither route. Each link through Gran
V\'ia contributes when the other link on that route is available
and the direct link is absent.
\end{example}

\FloatBarrier
\section{Cycles and alternative routes}

\subsection{Comparing payoffs on cycles}

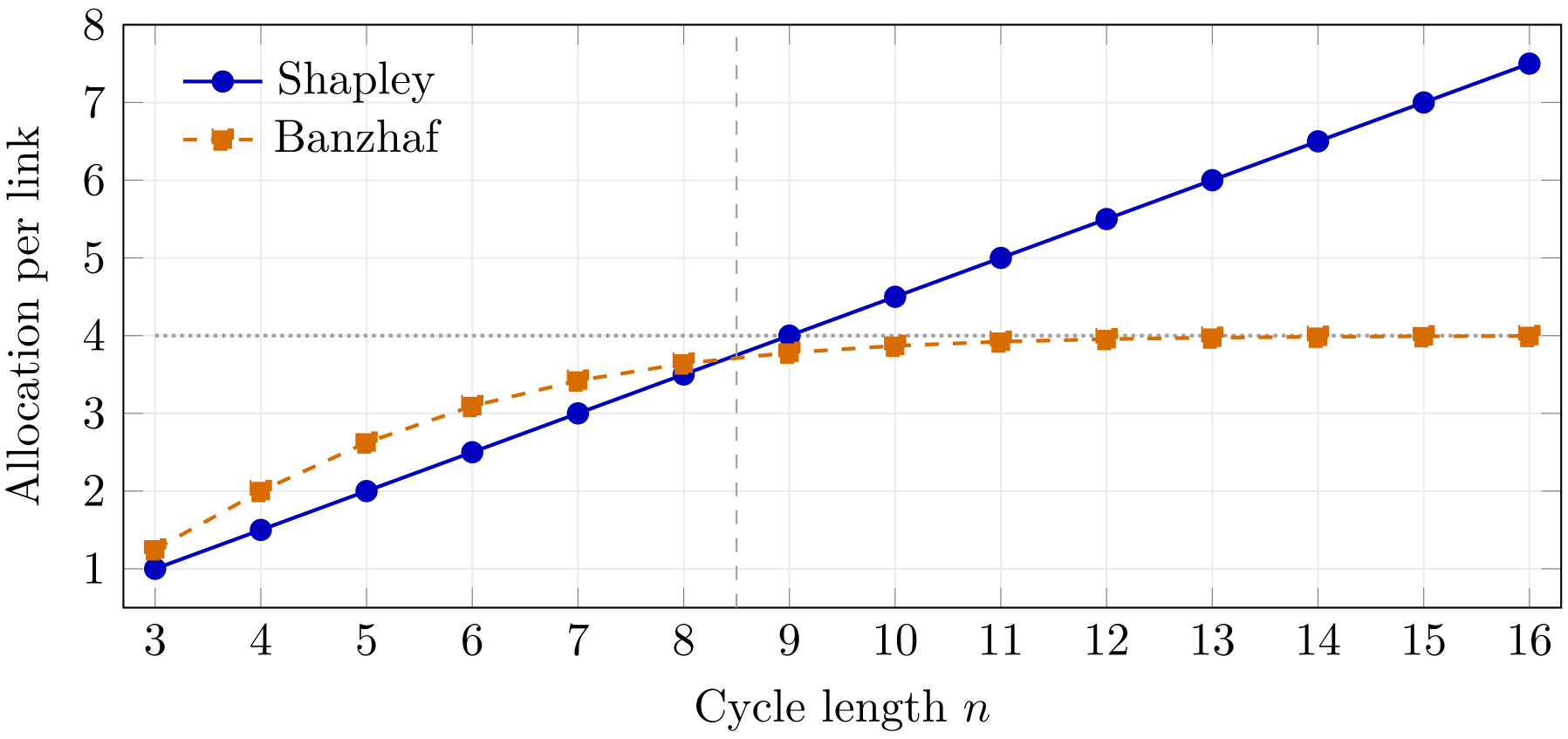
\begin{figure}[!htbp]
\centering
\begin{tikzpicture}
\begin{axis}[
 width=0.78\linewidth,
 height=6cm,
 xlabel={Cycle length $n$},
 ylabel={Allocation per link},
 xmin=2.7,
 xmax=16.3,
 ymin=0.5,
 ymax=8,
 xtick={3,...,16},
 ytick={1,...,8},
 legend style={
  draw=none,
  fill=none,
  font=\small
 },
 legend pos=north west,
 tick label style={font=\small},
 label style={font=\small},
 grid=major,
 grid style={gray!15},
 mark size=2pt
]

\addplot[
 gray!75,
 densely dotted,
 thick,
 forget plot
] coordinates {(3,4) (16,4)};

\addplot[
 blue!75!black,
 thick,
 mark=*,
 domain=3:16,
 samples=14
] {(x-1)/2};
\addlegendentry{Shapley}

\addplot[
 orange!85!black,
 thick,
 dashed,
 mark=square*,
 domain=3:16,
 samples=14
] {4-(x^2+3*x+4)/(2^x)};
\addlegendentry{Banzhaf}

\draw[gray!75,dashed]
 (axis cs:8.5,0.5)--(axis cs:8.5,8);

\end{axis}
\end{tikzpicture}
\caption{Shapley and Banzhaf edge values on cycles
with unit pairwise demands. The comparison reverses
between $C_8$ and $C_9$. The horizontal dotted line
indicates the limiting Banzhaf edge value.}
\label{fig:cyclecomparison}
\end{figure}

The larger of the two payoffs switches from Banzhaf to Shapley between $C_8$ and $C_9$
(Figure~\ref{fig:cyclecomparison}). On $C_8$ each link receives
$7/2$ under Shapley and $233/64$ under Banzhaf. On $C_9$ the
Shapley payoff reaches four, a bound the Banzhaf payoff approaches
from below.

To see why Banzhaf can give the larger payoff, write
$D=\sum_{i<j}d_{ij}$. Each pair contributes $-d_{ij}u_E$ to
the inclusion--exclusion formula, so $\Delta_{r_G}(E)=-D$.
The resulting deduction per link is $D/n$ under Shapley and
$D/2^{n-1}$ under Banzhaf. For $D>0$ and $n\geq3$, the Shapley
deduction is larger. Under unit demand on $C_3,\ldots,C_8$,
this difference more than offsets the higher Shapley weights
on paths of length at least three.

The same deduction applies to every link under a given rule,
so it cancels when we compare two links. Even with unequal
demands, only the path terms in (11) and
(12) affect their relative ranks.

\subsection{Alternative routes, bridges and demand sensitivity}
\label{sec:bridgesensitivity}

A bridge cannot substitute for another link
(see the bridge criterion in Section~4 of the main article). Nevertheless, alternative routes
on one side of the bridge may raise its Banzhaf payoff above its
Shapley payoff, even when every route serving positive demand
must cross it.

The reversal described in Section~6 of the main article also arises on a simple graph. We can now isolate
the effect of adding one link to the part shared by two routes.

\begin{example}
\label{ex:mad-bridge}

Consider the network obtained by removing Banco de
Espa\~na and link $a$ from the configuration in
Example~4.10 of the main article. Suppose that there is
unit demand between Sevilla and Callao and zero
demand between all other pairs of stations.

The two simple paths connecting Sevilla and Callao
have link sets $\{b,e\}$ and $\{b,c,d\}$. Both
contain the bridge $b$. The associated edge game
is therefore
\[
 r_G=
 u_{\{b,e\}}+
 u_{\{b,c,d\}}-
 u_{\{b,c,d,e\}}.
\]
The corresponding edge values of $b$ are
\begin{align*}
 \psi_b^{\Sh}(G)
 &=\frac{1}{2}+\frac{1}{3}-\frac{1}{4}
 =\frac{7}{12},\\
 \psi_b^{\Ba}(G)
 &=\frac{1}{2}+\frac{1}{4}-\frac{1}{8}
 =\frac{5}{8}.
\end{align*}
Hence, $\psi_b^{\Ba}(G)>\psi_b^{\Sh}(G)$.
For the remaining links, the allocations are
\[
 \begin{array}{c|cc}
  \text{Link} & \text{Shapley} & \text{Banzhaf}\\
  \hline
  c,d & \dfrac{1}{12} & \dfrac{1}{8}\\[8pt]
  e   & \dfrac{1}{4}  & \dfrac{3}{8}
 \end{array}
\]

Now restore Banco de Espa\~na and link $a$, and
move the origin of the unit demand from Sevilla
to Banco de Espa\~na, keeping Callao as the
destination. Let $G'$ denote the resulting
communication situation, which corresponds to
the second scenario in Example~4.10 of the main article.

As reported in Table~2 of the main article, the
comparison for link $b$ is now reversed,
\[
 \psi_b^{\Sh}(G')=
 \frac{23}{60}>
 \frac{5}{16}=
 \psi_b^{\Ba}(G').
\]
In both networks, link $b$ is indispensable for
satisfying the unit demand. Extending the common
segment of the two alternative paths by a single
link reverses the inequality between its edge
values while leaving the cycle unchanged.

This reversal also admits a reliability interpretation.
Under a common availability probability $t$, let
$I_b^G(t)$ and $I_b^{G'}(t)$ denote the importance
of bridge $b$ for the corresponding pair of stations
in each communication situation. In $G$, link $b$
is pivotal whenever either $e$ is available or both
$c$ and $d$ are available. In $G'$, link $a$ must
also be available. Hence,
\[
 I_b^G(t)=t+t^2-t^3,
 \qquad
 I_b^{G'}(t)=tI_b^G(t).
\]
Multiplying the importance function by $t$ changes
the relationship between its integral over $[0,1]$
and its value at $t=1/2$, thereby reversing the
comparison between the two edge values.
\end{example}

We can obtain the same reversal without adding a link.
It suffices to shift demand between two pairs of stations.

Consider the five-link network of
Figure~4 of the main article and let $G_\lambda$
denote the communication situation in which demand
between Sevilla and Callao is $1-\lambda$ and
demand between Banco de Espa\~na and Callao is
$\lambda$, with $\lambda\in[0,1]$. All other
pairwise demands are zero. The total demand remains equal to one, and bridge
$b$ is indispensable for satisfying both demands.
When $\lambda=0$, link $a$ is null, so its presence
does not affect the allocation of any other link
under either value. When $\lambda=1$, we recover
the second scenario in Example~4.10 of the main article. By linearity and the calculations in
Example~\ref{ex:mad-bridge}, we obtain
\begin{align*}
 \psi_b^{\Sh}(G_\lambda)
 &=
 (1-\lambda)\frac{7}{12}
 +\lambda\frac{23}{60}
 =
 \frac{7}{12}-\frac{\lambda}{5},\\
 \psi_b^{\Ba}(G_\lambda)
 &=
 (1-\lambda)\frac{5}{8}
 +\lambda\frac{5}{16}
 =
 \frac{5}{8}-\frac{5\lambda}{16}.
\end{align*}
Consequently,
\begin{equation}
 \psi_b^{\Sh}(G_\lambda)
 -
 \psi_b^{\Ba}(G_\lambda)
 =
 \frac{27\lambda-10}{240}.
 \label{eq:demandthreshold}
\end{equation}

\begin{figure}[!htbp]
\centering
\begin{tikzpicture}
\begin{axis}[
 width=.75\linewidth,
 height=5.8cm,
 xlabel={Demand parameter $\lambda$},
 ylabel={Allocation to link $b$},
 xmin=0,xmax=1,
 ymin=0.28,ymax=0.65,
 xtick={0,0.2,0.37037037,0.6,0.8,1},
 xticklabels={
  $0$,$0.2$,$\frac{10}{27}$,$0.6$,$0.8$,$1$
 },
 ytick={0.3,0.35,0.4,0.45,0.5,0.55,0.6,0.65},
 legend style={
  draw=none,
  fill=none,
  font=\small
 },
 legend pos=north east,
 tick label style={font=\small},
 label style={font=\small},
 grid=major,
 grid style={gray!15},
 clip=false
]

\addplot[
 blue!75!black,
 very thick,
 domain=0:1,
 samples=2
]
{7/12-x/5};
\addlegendentry{Shapley}

\addplot[
 orange!90!black,
 very thick,
 dashed,
 domain=0:1,
 samples=2
]
{5/8-5*x/16};
\addlegendentry{Banzhaf}

\draw[gray!80!black,densely dotted,thick]
 (axis cs:0.37037037,0.28)
 --
 (axis cs:0.37037037,0.50925926);

\addplot[
 only marks,
 mark=*,
 mark size=2pt,
 black,
 forget plot
]
coordinates {(0.37037037,0.50925926)};

\end{axis}
\end{tikzpicture}
\caption{Shapley and Banzhaf edge values of bridge
$b$ as unit demand is redistributed between the
two origin--destination pairs. The allocations
coincide at $\lambda=10/27$.}
\label{fig:demandswitch}
\end{figure}
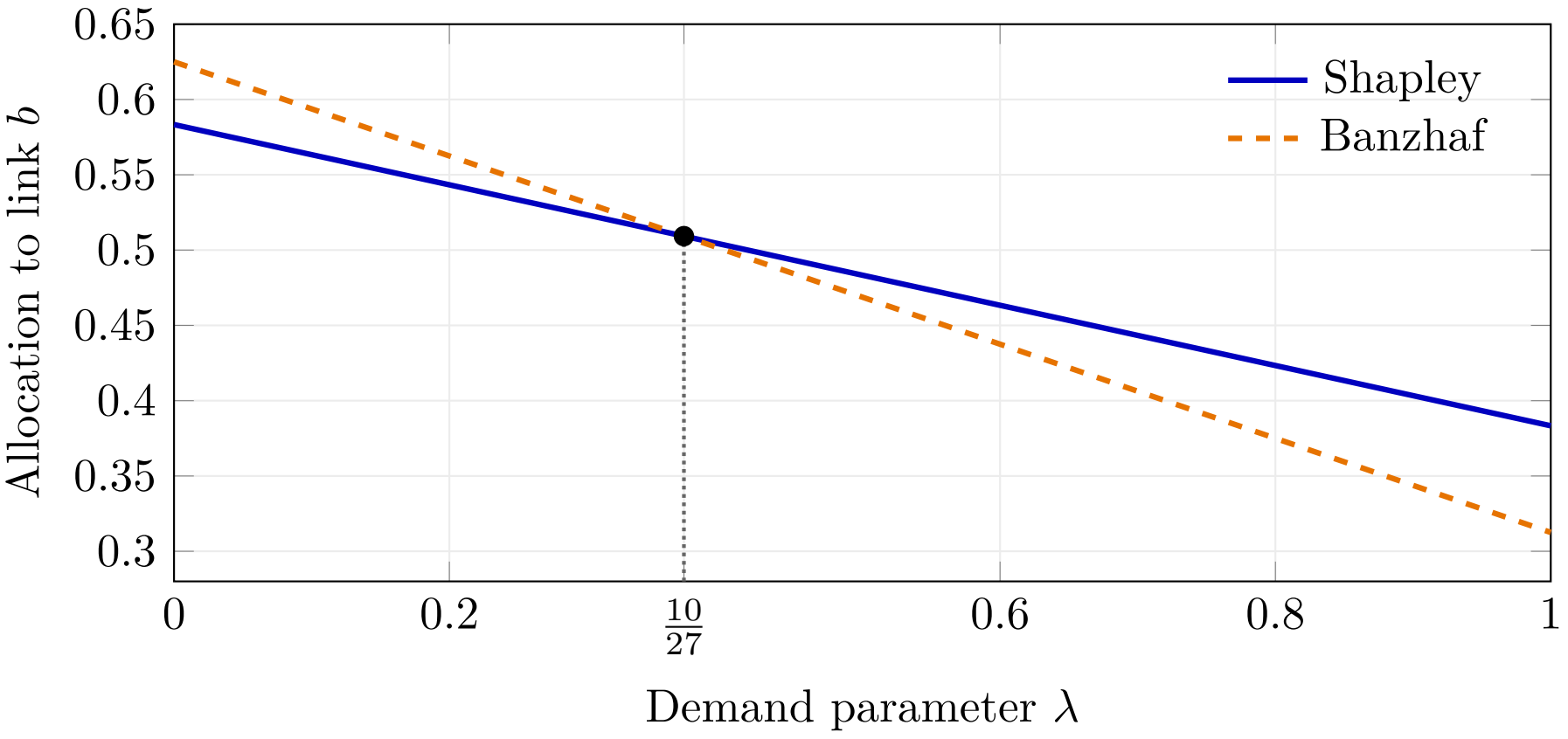

Both allocations decrease as demand shifts toward
Banco de Espa\~na, since satisfying this demand
requires an additional link. The Banzhaf allocation,
however, decreases more rapidly. As illustrated in
Figure~\ref{fig:demandswitch}, the two allocations
coincide at $\lambda=10/27$. Below this threshold,
the Banzhaf edge value is larger, while above it
the Shapley edge value is larger.

At $\lambda=10/27$ the two payoffs cross, although
neither route disappears and total demand stays at one.
For every $0<\lambda<1$, both pairs have positive demand and
alternative routes. The game therefore remains nonconvex by
Theorem~4.3. The sign of the payoff difference
depends on how the unit of demand is divided between the pairs.

\FloatBarrier
\section{Additional metro results}

\subsection{Seville: common rankings and different allocations}
\label{sec:seville}

We model the 21 passenger stations shown on the operator's
Line~1 map, from Ciudad Expo to Olivar de Quintos
\citep{seville,junta2026}. The infrastructure description lists
22 stations \citep{junta}. We use the passenger map to determine
which stations can serve as origins and destinations.

\setlength{\textfloatsep}{9pt}
\setlength{\intextsep}{6pt}
\captionsetup{skip=5pt}
\begin{figure}[!htb]
\centering
\includegraphics[width=\linewidth]{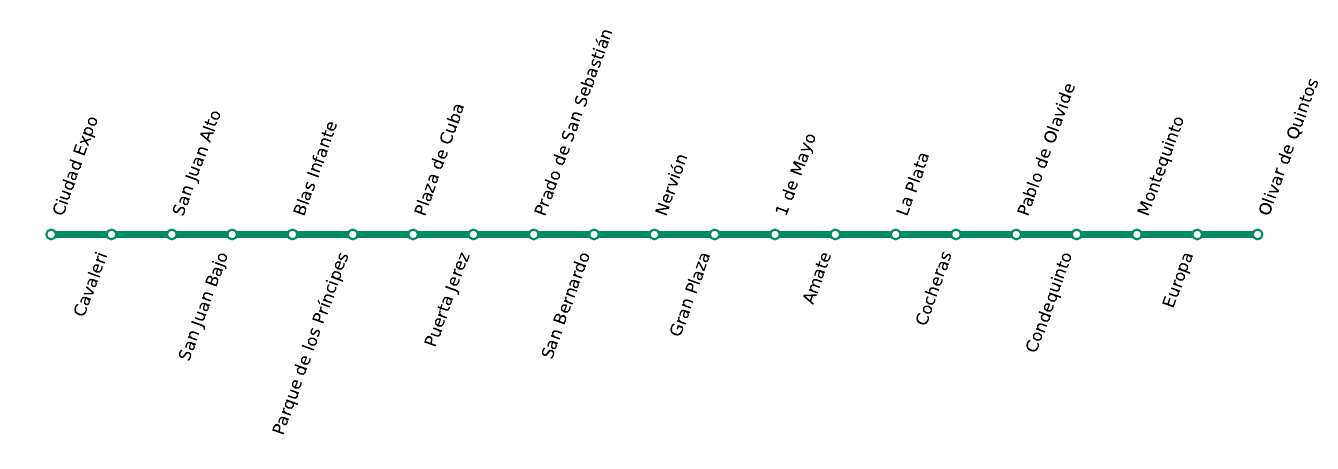}
\caption{Seville Metro Line~1. The diagram preserves station order.
Distances are schematic.}
\label{fig:sevnetwork}
\end{figure}

Numbering the stations in this order gives the path $P_{21}$
in Figure~\ref{fig:sevnetwork}. Let $e_k$ join stations $k$
and $k+1$. Removing $e_k$ separates $k$ stations from the
remaining $21-k$, so exactly $k(21-k)$ station pairs use $e_k$
on their unique path. Under unit demand,
\[
 \Bet_{e_k}(d)=k(21-k),\qquad k=1,\ldots,20.
\]
This expression and the path formula in Section~5 of the main article give the same
weak ranking for all three measures. San Bernardo--Nervi\'on
and Nervi\'on--Gran Plaza share first place, with 110 station
pairs using each segment.

\begin{table}[!htbp]
\centering
\small
\caption{Seville Metro Line~1 under unit demand. Each link $e_k$
and its reflection $e_{21-k}$ have identical scores.
Values and ratios are rounded to four decimal places.}
\label{tab:sev}
\begin{tabular}{@{}rlrrr@{}}
\toprule
$k$ & Segment & Shapley & Banzhaf & Banzhaf/Shapley\\
\midrule
1 & Ciudad Expo--Cavaleri & 3.5977 & 2.0000 & 0.5559\\
2 & Cavaleri--San Juan Alto & 6.1455 & 3.0000 & 0.4882\\
3 & San Juan Alto--San Juan Bajo & 8.1406 & 3.5000 & 0.4299\\
4 & San Juan Bajo--Blas Infante & 9.7468 & 3.7500 & 0.3847\\
5 & Blas Infante--Parque de los Pr\'incipes & 11.0442 & 3.8749 & 0.3509\\
6 & Parque de los Pr\'incipes--Plaza de Cuba & 12.0791 & 3.9374 & 0.3260\\
7 & Plaza de Cuba--Puerta Jerez & 12.8807 & 3.9685 & 0.3081\\
8 & Puerta Jerez--Prado de San Sebasti\'an & 13.4679 & 3.9839 & 0.2958\\
9 & Prado de San Sebasti\'an--San Bernardo & 13.8533 & 3.9912 & 0.2881\\
10 & San Bernardo--Nervi\'on & 14.0442 & 3.9941 & 0.2844\\
\bottomrule
\end{tabular}
\end{table}

\begin{figure}[!htb]
\centering
\begin{tikzpicture}
\begin{axis}[
 width=.91\linewidth,height=5.1cm,
 xlabel={Link index $k$},ylabel={Share of maximum score},
 xmin=.65,xmax=20.35,ymin=.12,ymax=1.05,
 xtick={1,3,5,7,9,10,11,13,15,17,19,20},
 ytick={.2,.4,.6,.8,1},
 legend style={draw=none,fill=none,font=\small,
 at={(.5,-.35)},anchor=north,legend columns=3},
 tick label style={font=\small},label style={font=\small},
 grid=major,grid style={gray!18},mark size=1.7pt]
\addplot[thick,blue!75!black,mark=*] coordinates {
(1,.25617) (2,.43758) (3,.57964) (4,.69401) (5,.78639)
(6,.86008) (7,.91715) (8,.95897) (9,.98641) (10,1)
(11,1) (12,.98641) (13,.95897) (14,.91715) (15,.86008)
(16,.78639) (17,.69401) (18,.57964) (19,.43758) (20,.25617)};
\addlegendentry{Shapley}
\addplot[thick,orange!85!black,dashed,mark=square*] coordinates {
(1,.50073) (2,.75110) (3,.87628) (4,.93887) (5,.97016)
(6,.98579) (7,.99358) (8,.99743) (9,.99927) (10,1)
(11,1) (12,.99927) (13,.99743) (14,.99358) (15,.98579)
(16,.97016) (17,.93887) (18,.87628) (19,.75110) (20,.50073)};
\addlegendentry{Banzhaf}
\addplot[black!75,densely dotted,thick,mark=triangle*,
 domain=1:20,samples=20] {x*(21-x)/110};
\addlegendentry{Betweenness}
\end{axis}
\end{tikzpicture}
\caption{Relative scores on Seville Metro Line~1. Each series
is divided by its own maximum for this figure only.}
\label{fig:sev}
\end{figure}
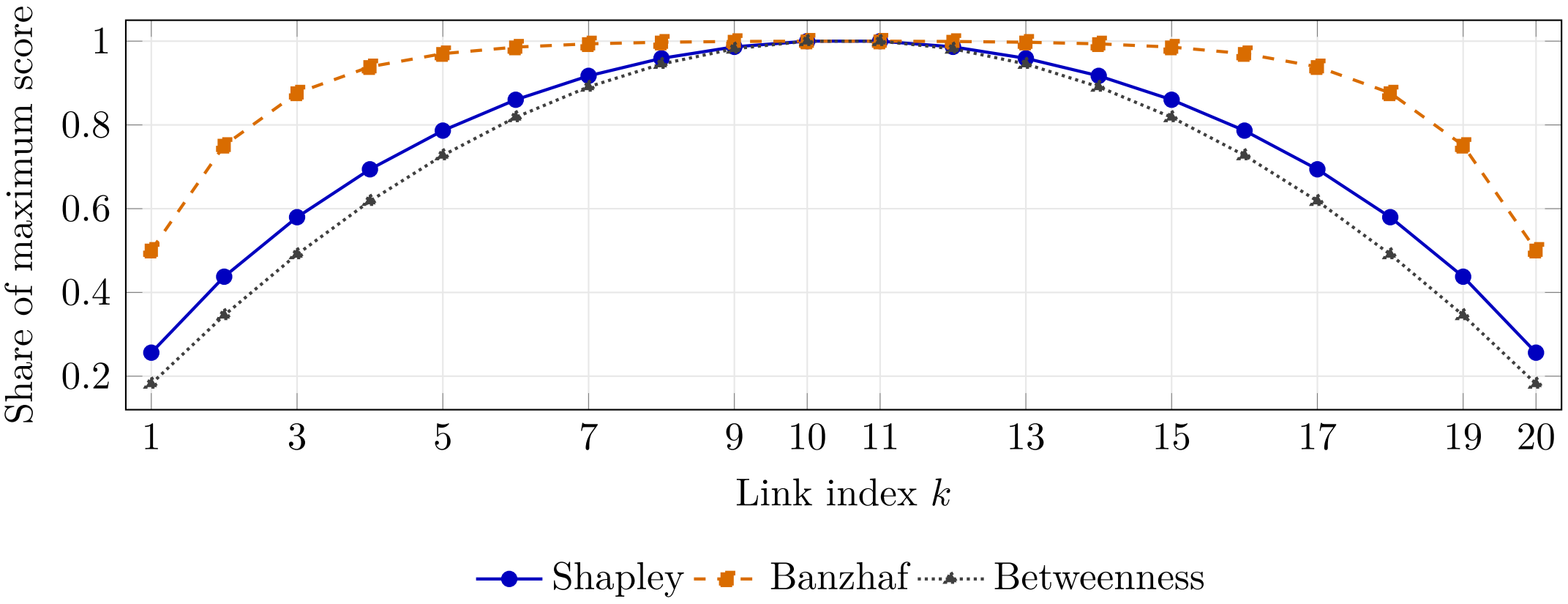

Table~\ref{tab:sev} reports the exact allocations computed from
the path formula in Section~5 of the main article, rounded for presentation. The
Shapley value exceeds the Banzhaf value on every link. The
Banzhaf value is about $56\%$ of the Shapley value at the ends
of the line and only $28\%$ at the center. To compare the profiles independently of their scales, we divide
each score by the maximum for its own measure
(Figure~\ref{fig:sev}). The outermost links receive $25.6\%$ of
the maximum Shapley value and $50.1\%$ of the maximum Banzhaf
value. By the fifth link, these shares reach $78.6\%$ and
$97.0\%$, respectively. In fact, all twelve links from $e_5$
to $e_{16}$ lie within $3\%$ of the Banzhaf maximum, compared
with just four under Shapley.

\clearpage
The difference reflects the weight assigned to long paths.
Moving toward the center brings many more station pairs into
the calculation, but a pair at distance $\ell$ contributes only
$2^{1-\ell}$ under Banzhaf, compared with $1/\ell$ under Shapley
and one under betweenness. The Banzhaf profile therefore levels
off near four in the original units. The agreement in rankings
observed here need not persist under other demand patterns on
$P_{21}$ (Corollary~5.2).

\FloatBarrier
\subsection{Central Madrid under unit demand}

\begin{figure}[!htb]
\centering
\includegraphics[width=.65\linewidth]{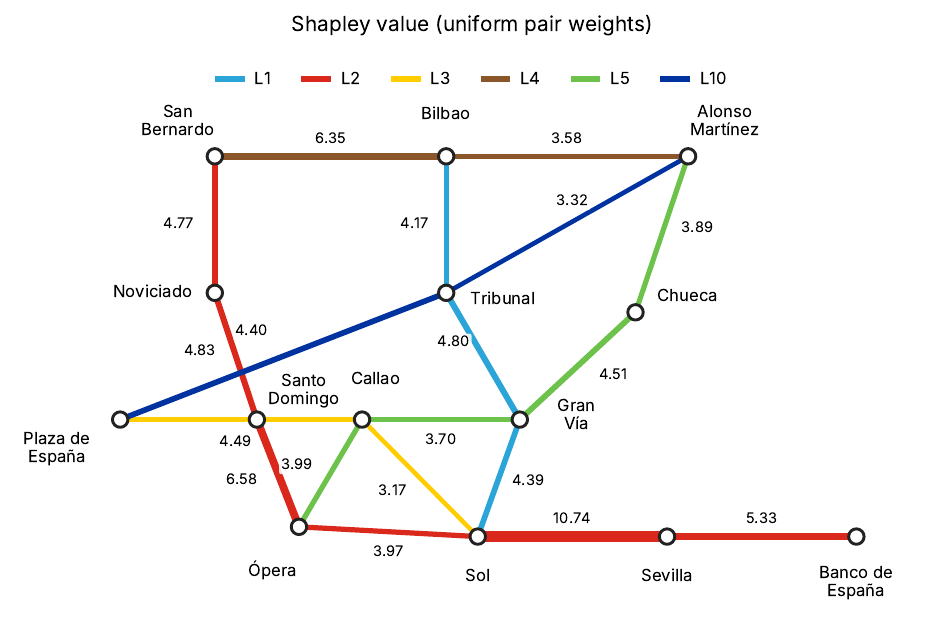}\par
{\small (a) Shapley edge values\par}
\medskip
\includegraphics[width=.65\linewidth]{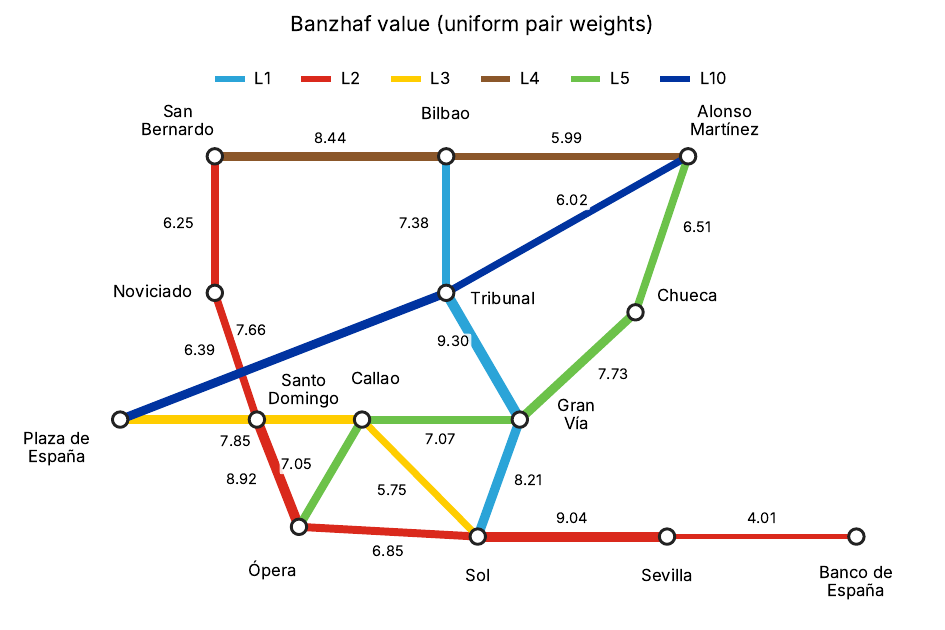}\par
{\small (b) Banzhaf edge values\par}
\caption{Edge values in central Madrid. Both panels use the same line width $0.7+5x/11$ in points for an unnormalized score $x$.}
\label{fig:centralscores}
\end{figure}

Figure~\ref{fig:centralscores} uses a common scale for both rules.
The Banzhaf value exceeds the Shapley value on all
17 links that belong to cycles, while the reverse holds on the
two bridges. This pattern is specific to the network and demand
vector considered here, as Example~\ref{ex:mad-bridge} illustrates.
The Shapley allocations sum to 91, whereas the unnormalized
Banzhaf allocations sum to approximately $136.4255$.

Shapley and betweenness both rank Sevilla--Sol first. The next
two segments under betweenness are
Gran V\'ia--Sol and \'Opera--Santo Domingo. Gran V\'ia--Sol
ranks only eleventh under Shapley and fifth under Banzhaf.

\pagebreak
Under unit demand, several station pairs have alternative routes,
so the edge game is nonconvex by Theorem~4.3.
Suppose instead that the only positive demand is one unit between
Banco de Espa\~na and Sol. The unique path serving this pair
consists of $a$ (Banco de Espa\~na--Sevilla) and $b$ (Sevilla--Sol),
so $r_G=u_{\{a,b\}}$.
The game is now convex and each rule
assigns $1/2$ to each bridge
(Theorems~4.1 and~4.3 and
Corollary~4.6). The remaining 17 links are null.

\FloatBarrier